\documentclass[12pt]{article}
\usepackage[margin=1in]{geometry}
\usepackage{amsmath,amssymb,amsthm}
\usepackage{float}
\usepackage{needspace}
\usepackage{graphicx}
\usepackage{subcaption}
\usepackage{setspace}
\usepackage[authoryear,round]{natbib}
\usepackage[colorlinks=true,allcolors=blue]{hyperref}
\newtheorem{proposition}{Proposition}
\newtheorem{corollary}{Corollary}
\newtheorem{theorem}{Theorem}
\newtheorem{lemma}{Lemma}

\title{Designing Encouragement Experiments under Partial Identification}
\author{Carlos Chavez}
\date{\today}

\begin{document}
\maketitle

\begin{abstract}
Many experiments randomize an incentive, such as a price, and let people decide whether to take the treatment. When the policy of interest reaches people whom no incentive moves, its effect is only partially identified, and more participants do not remove this uncertainty. I show how to choose the incentives, the number of participants at each one and the estimator to make the worst-case confidence interval as short as possible within a budget. The best design is often unusual, because equally spaced take-up rates need not be optimal, comparing the two policies directly can be worse than accepting some bias, and an expensive arm with universal take-up may be better left out. With a large budget, the shortest guaranteed interval adds what the best incentives leave unknown to sampling error. In a calibration to a water-filter experiment in Ghana, the optimal design cuts the worst-case interval by half or more.


\end{abstract}

\section{Introduction}\label{sec:introduction}

A researcher who designs an encouragement experiment, such as a price or subsidy experiment for a health product, has to decide which incentives to offer and how many participants to assign to each of them. The policy that motivates the experiment is often one that the experiment cannot implement, for example the use of a product by every household when even a free product is not taken by all of them, or the effect on households that respond only to prices that the experiment does not offer. In that case the parameter of interest depends on the response of individuals whom no arm of the experiment reaches, and a larger sample does not remove this uncertainty. The choice of incentives then determines two things at the same time, what the experiment can identify and how precisely it can estimate it. Adding arms can reduce what remains unidentified, but it also changes how the available participants are distributed across the incentives. In this paper I study how to choose the incentives, the number of participants at each incentive and the estimator together, when the parameter is partially identified and the experiment has a fixed budget.

In the latent index model of treatment, an incentive moves the probability of take-up, and the parameters of interest are weighted integrals of the marginal treatment effect, which include the average treatment effect, the effect on compliers and the policy-relevant effects of \citet{heckman2005structural}. With outcomes bounded between zero and one, I show that the largest width of the identified set over all possible data is an approximation error. The weight that defines the parameter has to be approximated by step functions that jump only at the propensities generated by the experiment, once for the treated responses and once for the untreated ones, and the width is the sum of the two errors, each measured by the integral of the absolute difference. The width has one part that comes from extrapolation, beyond the lowest and the highest propensities, and another that comes from interpolation between arms, and recording who takes the treatment can reduce it, because then the treated and untreated responses are approximated separately. The same representation shows that the obvious design is not always the best one. For a parameter that gives more weight to individuals who are harder to persuade, which I use as a running example, three arms placed optimally leave a width of 0.19, while three equally spaced arms at the propensities zero, one half and one leave a width of 0.25 with any sample size.

With a finite budget the researcher also chooses how many participants to assign to each arm, and arms can have different costs, for example because a low price costs more when more people buy the subsidized product. I evaluate a design by adding the largest bias of the estimator to a normal critical value times its largest standard deviation. These two quantities also give the shorter interval of \citet{armstrong2018optimal,armstrong2020simple}, which I use for inference. For a given set of candidate incentives, choosing the arms, the allocation and the estimator is a convex problem, and the shape of the parameter determines where the best design places its arms. With equal costs and every propensity available, the optimal design for the running example spreads the participants over a continuum of incentives and puts close to half of them in an arm with universal take-up. When the weight is constant on the propensities that the incentives can reach, as for the average treatment effect, the effect on individuals who never take the treatment and the effect of universal take-up, it is optimal to use only the lowest and the highest incentives as long as the cost is concave. When the largest attainable propensity is below one, an optimal design can leave an interval without arms just below it.

Once the budget and the costs enter the problem, the direct experiment, which randomizes between the two policies that define the parameter and compares mean outcomes, can be worse than a design that accepts some bias in exchange for a smaller variance, even when both policies can be implemented. Also, when the arm with universal take-up is expensive enough, as with a free product, the optimal design with a small budget leaves it out, because the reduction in sampling error more than compensates for the increase in the largest bias.

For the average treatment effect and other parameters that stay partially identified under the best incentives that can be offered, I find the shortest interval that an experiment within the budget can guarantee when the budget is large, and its length has two parts. The first is the largest width of the identified set under the best incentives, which no design can guarantee to reduce, and the second is a sampling term that falls in proportion to one over the square root of the budget and whose size I give in closed form. This lower bound is the main theoretical result of the paper. It holds for any interval that keeps its coverage whatever the responses of the participants are, and not only for intervals built from weighted sums of the arm means, and it applies to every experiment that fixes its incentives and sample sizes in advance, as most field experiments do, even when the researcher knows how many people take the treatment at each incentive. It also applies to a researcher who learns these take-up rates from an independent pilot that records only decisions, because a researcher who knows the rates could simulate that pilot. A design with a few arms attains the bound for the average treatment effect and similar parameters, and a design that spreads the participants over many incentives attains it for the running example, and at moderate budgets the bound is already close to the length of these designs.

When the take-up rates are not known before the experiment, using estimated rates as if they were known can give intervals with very low coverage, particularly when the parameter depends on take-up at the ends of the attainable range. I propose a procedure that uses an independent pilot to build bands for the take-up rates and adds the remaining error to the bias, and in the simulations it attains at least the nominal coverage. I also characterize the best design that uses no information on the take-up rates. Since the researcher observes take-up, there are estimators whose largest bias and variance do not depend on the take-up rate of the arm, and the best of them solves a one-dimensional problem. This design is hard to improve on with a pilot that only observes decisions at a few prices, so that the value of a pilot depends on the budget, on the parameter and on how much each pilot observation reveals. When the mechanism allows it, a pilot in which each participant bids for the product reveals one purchase threshold per participant, and together these thresholds trace the whole take-up curve. The bands become about six times narrower, and for the running example the pilot improves on the design without one already at the smallest budget that I consider.

In the water-filter experiment of \citet{berry2020eliciting} in northern Ghana, which is the first of two applications to clean water, the bids give a take-up curve over the whole range of prices, so the same budget can be spent on different experiments. In this calibration, the optimal design for the running example reduces the worst-case length of the interval by 51 to 54 percent with respect to the three posted prices of the original experiment, and for the average treatment effect it reduces it by about 70 percent, a gain that the best design with at most three prices already achieves because what matters is to place the prices at zero and at the top of the range. In the chlorine experiment of \citet{dupas2023expanding} in Malawi, even free coupons raise chlorine use only to about one third of households, so the experiment reaches a short interval of take-up rates, and recording chlorine use reduces the worst-case length by 25 to 33 percent. The applications also separate what a design guarantees before the experiment from what the data deliver after it. Once the experiment has been run, the observed take-up and outcomes give estimated bounds that are simple functions of the means in each arm, and the resulting intervals are much shorter than the worst case that guides the design.

The identification results build on the marginal treatment effect framework of \citet{heckman1999local,heckman2005structural} and on the bounds for weighted integrals of marginal treatment effects of \citet{mogstad2018using} and \citet{marx2024sharp}, which take the support of the instrument as given. \citet{mogstad2018identification} explain that these bounds depend on how far the target is from the variation generated by the instrument, and in this paper that distance becomes a choice of the researcher. Bounds on treatment effects go back to \citet{manski1990nonparametric}, and their use for policies that an experiment does not implement appears in \citet{brinch2017beyond} and \citet{kowalski2023behaviour}. \citet{maringgele2026optimal} are closer to this paper, because they select a set of experiments under a cost constraint to obtain a guaranteed reduction in the width of causal bounds, although their experiments come from a finite menu and the width does not include sampling error. \citet{epanomeritakis2025learning} also choose the experiment, the allocation of the sample and the estimator together, but the partial identification in their problem comes from the unknown bias of observational evidence, and they minimize a regret criterion instead of the length of an interval. \citet{higbee2025policy} uses an experiment with four electricity prices to choose a subsidy policy, and \citet{montielolea2026decision} and \citet{stoye2012minimax} study treatment choice when the effects are partially identified, while here the parameter is given and the experiment is chosen to learn about it. In marketing, \citet{daljord2023design} and \citet{waisman2025multicell} use experiments with several cells to estimate marginal treatment effects of promotions and advertising, and \citet{morrison2025constrained} design a binary instrument in a partially linear model.

On the design side, \citet{hahn2011adaptive} use a pilot to choose the propensity score of a second stage, \citet{kasy2016experimenters} and \citet{banerjee2020theory} treat the assignment of treatment as a decision problem, \citet{manski2016sufficient} choose the sample size for treatment choice instead of power, and \citet{oprescu2025efficient} and \citet{higbee2026experimental} adapt the assignment to noncompliance and to a later policy choice. These papers choose experiments to improve estimation or a later decision, while in this paper the incentives determine what can be learned about a fixed parameter, and the design has to account for the uncertainty that remains with any sample size. The design criterion uses the bias-aware intervals of \citet{donoho1994statistical} and \citet{armstrong2018optimal,armstrong2020simple}, which \citet{imbens2019optimized} also optimize by convex programming in regression discontinuity designs, and it is related to the robust designs of \citet{wiens1990robust,wiens1992minimax,wiens2026minimum}, which choose the design points of a regression when the model may be misspecified. The frontier, in turn, complements the work on confidence sets for partially identified parameters of \citet{imbens2004confidence}, \citet{chernozhukov2007estimation} and \citet{stoye2009more}, which takes the data as given and builds the interval, while here the data are chosen so that the interval is short. Finally, the use of bids in the pilot follows \citet{chassang2012selective} and \citet{berry2020eliciting}, who use the willingness to pay of participants to learn about the heterogeneity of treatment effects, and \citet{burchardi2021testing}, who study how these mechanisms work in the field.

Section~\ref{sec:identification} presents the identification results, Sections~\ref{sec:design} and~\ref{sec:results} set up and solve the design problem, Section~\ref{sec:inference} studies inference, the minimax frontier and the learning of take-up rates, and Section~\ref{sec:applications} presents the applications. The proofs are in the appendices.

\section{Identification}\label{sec:identification}

Consider an experiment in which a researcher assigns an incentive $Z$, such as a price, a subsidy or a coupon, and observes a binary treatment $D$ and an outcome $Y$. I assume that the potential outcomes $Y(0)$ and $Y(1)$ take values in $[0,1]$, that the observed outcome is $Y=DY(1)+(1-D)Y(0)$, so that the incentive affects the outcome only through treatment, and that the incentive is independent of $(Y(0),Y(1),U)$. Treatment follows the latent-index representation of \citet{heckman2005structural}, $D=\mathbf{1}\{U\le p(Z)\}$, where $p(Z)$ is the propensity score induced by the incentive and $U$ is the unobserved resistance to treatment, normalized to be uniform on $[0,1]$. The bound is imposed on the potential outcomes and not only on the observed outcome because, when the experiment cannot reach every propensity, some potential outcomes are never observed. Under these assumptions the potential outcomes enter the problem through the marginal treatment response functions $m_d(u)=E[Y(d)\mid U=u]$ for $d\in\{0,1\}$, which take values in $[0,1]$, and I do not impose any other restriction on them.

An arm with propensity $p$ produces two moments that depend on the response functions in a simple way,
\begin{equation}\label{eq:moments}
T(p)=E[YD\mid p(Z)=p]=\int_0^{p} m_1(u)\,du,\qquad C(p)=E[Y(1-D)\mid p(Z)=p]=\int_p^{1} m_0(u)\,du .
\end{equation}
The treated moment $T(p)$ is the integral of the treated response over the individuals who take the treatment at propensity $p$, while the untreated moment $C(p)$ is the integral of the untreated response over those who do not. A researcher who records only the outcome observes the sum $\mu(p)=T(p)+C(p)$. I call the first information structure the full model and the second the mean-only model. The distinction matters for design because the two moments in \eqref{eq:moments} restrict $m_1$ on $[0,p]$ and $m_0$ on $[p,1]$ separately, while $\mu(p)$ only restricts a combination of the two.

The parameters of interest are weighted integrals of the marginal treatment effect,
\begin{equation}\label{eq:target}
\theta=\int_0^1 w(u)\,\{m_1(u)-m_0(u)\}\,du ,
\end{equation}
where the weight $w$ is an integrable function chosen by the researcher. The average treatment effect corresponds to $w=1$, the effect on the compliers of an instrument that moves the propensity from $p$ to $p'$ corresponds to $w(u)=\mathbf{1}\{p<u\le p'\}/(p'-p)$, and the per-capita effect of a policy that changes the distribution of propensities corresponds to the policy-relevant weights of \citet{heckman2005structural}. In most of the paper I use $w(u)=u$ as a running example. This weight is the per-capita effect of moving the whole population from a price lottery that makes the probability of take-up uniform to universal treatment, and it puts more weight on individuals with high resistance, who are the ones that a small number of experimental arms does not reach.

Let $\mathcal{P}=\{p_1<\dots<p_K\}$ be the set of propensities generated by the experiment. The identified set for $\theta$ is the set of values of \eqref{eq:target} over all pairs $(m_0,m_1)$ with values in $[0,1]$ that reproduce the observed moments, as in \citet{mogstad2018using}. Its width depends on the data, and for design it is useful to consider the largest width over all data-generating processes, because before the experiment the researcher does not know which moments will be observed. Once the experiment has been conducted, the observed moments determine the identified set, which can be much narrower than this worst case, and I return to this distinction in Section~\ref{sec:applications}. Two pairs that reproduce the same moments differ by functions $h_0,h_1$ with values in $[-1,1]$ whose integrals over the relevant intervals are zero, and any such difference is generated by the two admissible pairs $(1\pm h_0)/2$ and $(1\pm h_1)/2$. Therefore the worst-case width is
\begin{equation}\label{eq:width}
W(\mathcal{P})=\sup\Big\{\int_0^1 w\,(h_1-h_0)\,du \;:\; |h_d|\le 1,\ \textstyle\int_0^{p}h_1=\int_p^1 h_0=0 \text{ for all } p\in\mathcal{P}\Big\}
\end{equation}
in the full model, and the same expression with the single restriction $\int_0^{p}h_1+\int_p^1 h_0=0$ in the mean-only model. Building on the moment-based framework of \citet{mogstad2018using} and the sharp bounds of \citet{marx2024sharp}, I write both widths as approximation problems, which is convenient when the experimental support is a design variable.

\begin{proposition}\label{prop:width}
Let $\mathcal{F}_1(\mathcal{P})$ be the set of functions $f(u)=\sum_k a_k\mathbf{1}\{u<p_k\}$ and $\mathcal{F}_0(\mathcal{P})$ the set of functions $h(u)=-\sum_k b_k\mathbf{1}\{u>p_k\}$, with real coefficients. In the full model,
\[
W(\mathcal{P})=\min_{f\in\mathcal{F}_1(\mathcal{P})}\int_0^1|w-f|\,du+\min_{h\in\mathcal{F}_0(\mathcal{P})}\int_0^1|w-h|\,du ,
\]
and in the mean-only model the same expression holds with the two minimizations replaced by a joint minimization over coefficients that satisfy $a_k=b_k$ for every arm.
\end{proposition}

The functions in $\mathcal{F}_1(\mathcal{P})$ are constant on the cells $[0,p_1],[p_1,p_2],\dots,[p_{K-1},p_K]$ and equal to zero above $p_K$, while those in $\mathcal{F}_0(\mathcal{P})$ are constant on the cells $[p_1,p_2],\dots,[p_K,1]$ and equal to zero below $p_1$. An experiment therefore fails to identify $\theta$ for two reasons that the proposition keeps separate. The first is extrapolation, because nothing is learned about $m_1$ above the largest propensity or about $m_0$ below the smallest one, and the second is interpolation, because between two arms the experiment only reveals integrals of the response functions. For the average treatment effect only the first reason operates, and the width is $p_1+(1-p_K)$, which is the length of the bounds of \citet{heckman1999local} for an outcome bounded between zero and one. For $w(u)=u$ both reasons operate, and the proposition gives the width of any design in closed form, which leads to the best design with $J$ arms.

\begin{corollary}\label{cor:jarms}
For $w(u)=u$ in the full model, when every propensity in $[0,1]$ is attainable, the design with $J\ge 2$ arms that minimizes $W(\mathcal{P})$ places the arms at $p_j=(3j-1)/(3J-1)$, for $j=1,\dots,J$, and its width is $3/\{2(3J-1)\}$.
\end{corollary}

\begin{figure}[H]
\centering
\caption{Identification as approximation}\label{fig:approx}
\begin{subfigure}[t]{0.48\textwidth}\centering
\caption{Treated side}
\includegraphics[width=\textwidth]{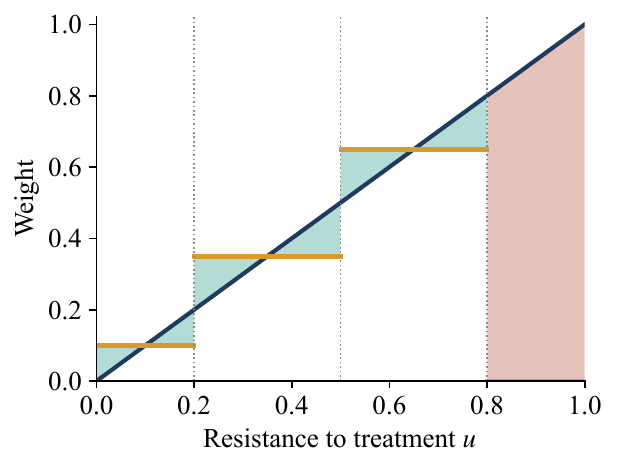}
\includegraphics[scale=0.68]{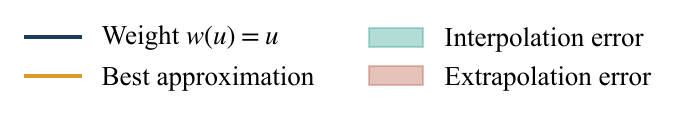}
\end{subfigure}\hfill
\begin{subfigure}[t]{0.48\textwidth}\centering
\caption{Untreated side}
\includegraphics[width=\textwidth]{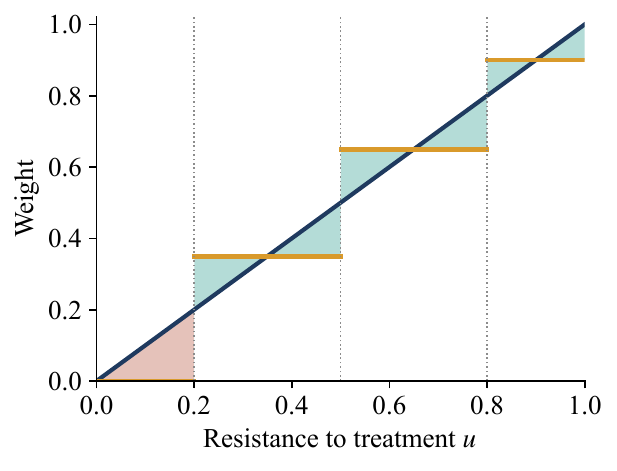}
\includegraphics[scale=0.68]{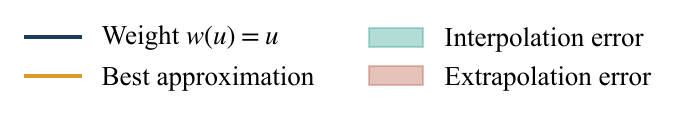}
\end{subfigure}

\vspace{0.5em}
\begin{subfigure}[t]{0.48\textwidth}\centering
\caption{Width and number of arms}
\includegraphics[width=\textwidth]{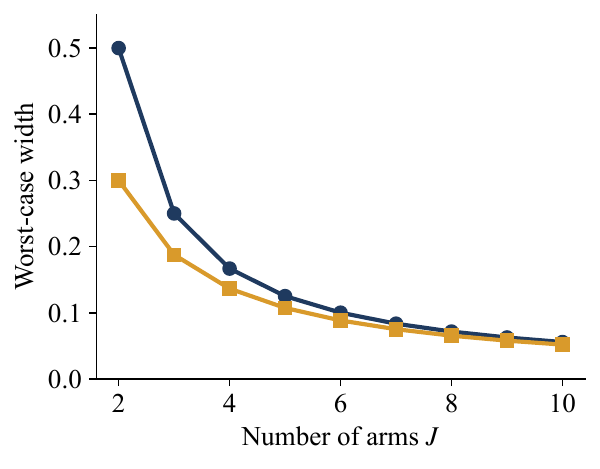}
\includegraphics[scale=0.7]{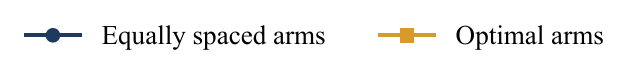}
\end{subfigure}
\begin{minipage}{0.95\textwidth}
\vspace{0.5em}
\footnotesize Notes. Full model and $w(u)=u$. Panels (a) and (b) use arms at 0.2, 0.5 and 0.8 and show the best approximations of Proposition~\ref{prop:width}, which equal the median of $u$ on each cell where they can take any constant value and zero where the experiment extrapolates, and the shaded areas add up to the worst-case width of 0.31. Panel (c) shows the widths $1/\{2(J-1)\}$ of $J$ equally spaced arms on $[0,1]$ and $3/\{2(3J-1)\}$ of the design of Corollary~\ref{cor:jarms}.
\end{minipage}
\end{figure}

With three arms the best design is $(0.25,0.625,1)$, with a width of $0.1875$, while three equally spaced arms at $0$, $0.5$ and $1$ leave a width of $0.25$ even with an infinite sample. The best design does not use the propensity zero because leaving the region below the first arm costs only $\tfrac34p_1^2$, which is small because the weight is small near zero, while moving the first arm up shortens every other cell, which is where resistance is high and the weight is large. In every case the width falls only at the rate $1/J$, so that a design with a few arms has a floor that a larger sample does not remove. Figure~\ref{fig:approx} shows the two approximations for arms at 0.2, 0.5 and 0.8. On the treated side the experiment loses 0.18 above the last arm and 0.055 to interpolation, while on the untreated side it loses 0.02 below the first arm and again 0.055 to interpolation, so that most of the width comes from the individuals with the highest resistance, whose treated response no arm reveals.

Proposition~\ref{prop:width} also shows how the two information structures differ, because the mean-only model forces the two approximating functions to share the same coefficients. Any measurable function with values in $[-1,1]$ is the marginal treatment effect of an admissible pair, for example $m_1=(1+\tau)/2$ and $m_0=(1-\tau)/2$ for a function $\tau(u)$. Consequently, for affine estimators of contrasts of $\mu$ whose coefficients sum to zero, the worst-case bias in the mean-only model coincides with the worst-case bias over a class of regression functions with Lipschitz constant one, which has been studied by \citet{sacks1984some}, \citet{donoho1994statistical} and \citet{armstrong2018optimal}. The equivalence does not extend to estimators that do not preserve contrasts, because the latent-index model also restricts the level of $\mu$ given its slope, and it does not extend to the full model, in which $T$ and $C$ are monotone with slopes in $[0,1]$ and $[-1,0]$ and each of them carries information on a single response function. Both identified sets are those implied by the moments of each arm. With binary outcomes these moments determine the distribution of the data in each arm, while with other bounded outcomes the whole distribution can restrict the response functions further.

Both information structures identify the target in the limit of a dense design with full support, so the difference between them is small when the experiment can reach every propensity, and it becomes large when it cannot. Suppose that the largest attainable propensity is $H<1$, because even with the largest feasible incentive some individuals do not take the treatment. For $w(u)=u$ and a dense set of arms on $[0,H]$ with $H\ge 1/2$, the worst-case width is $1-H^2$ in the mean-only model and $(1-H^2)/2+(1-H)^2/4$ in the full model, so that observing treatment status reduces the width by $(1+3H)/\{4(1+H)\}$, which is between 42 and 49 percent for $H$ between 0.5 and 0.9. The reason is that $C(H)$ reveals the integral of the untreated response over the individuals who never take the treatment, while $\mu(H)$ mixes it with the treated response of those who do. In the same way, if the treatment cannot be withdrawn from the share $a\le 1/2$ of individuals who already receive it, the effect on these individuals has a worst-case width of two in the mean-only model and one in the full model, because $T(a)$ identifies their average treated outcome and only the untreated one remains unknown. Results of this type appear in \citet{heckman1999local}, \citet{brinch2017beyond}, \citet{mogstad2018using} and \citet{kowalski2023behaviour}, and I do not claim them as new. They matter here because they determine how an experiment should be designed when the policy of interest cannot be implemented as an experimental arm.

\section{Design}\label{sec:design}

The width in Proposition~\ref{prop:width} is a property of an infinite sample, while a real experiment has a budget and therefore a finite number of observations in each arm. I consider a design that chooses the arms, the number of observations in each arm and the estimator at the same time. In this section and the next the researcher knows the propensity that each feasible incentive induces and its cost, and makes these choices before observing any data, while Section~\ref{sec:inference} considers the case in which the propensities have to be learned. An arm with propensity $p_k$ costs $c_k>0$ per observation, the experiment assigns $n_k$ observations to it, and the budget constraint is $\sum_k c_k n_k\le B$. The cost can include the survey and the incentive itself, so that in a price experiment an arm with a low price costs more because more individuals buy the subsidized product, and in that case $c_k$ is an expected cost and the constraint holds in expectation. I treat the $n_k$ as continuous, which is a relaxation of the integer problem that I return to in Section~\ref{sec:inference}.

I use affine estimators of the form
\begin{equation}\label{eq:estimator}
\hat\theta=\sum_{k=1}^{K}\Big\{a_k\,\overline{D(Y-\tfrac12)}_k+b_k\,\overline{(1-D)(Y-\tfrac12)}_k\Big\},
\end{equation}
where the bars denote sample means in arm $k$. Centering the outcome at one half is convenient because it makes the worst-case variance simple, and the centering does not require an intercept because the target \eqref{eq:target} uses the same weight for both response functions. The mean-only model corresponds to the restriction $a_k=b_k$, because then the estimator only uses the mean of $Y$ in each arm.

The estimator \eqref{eq:estimator} implies two step functions, $f(u)=\sum_k a_k\mathbf{1}\{u<p_k\}$ and $h(u)=-\sum_k b_k\mathbf{1}\{u>p_k\}$, which play the role of the approximating functions in Proposition~\ref{prop:width}. Using \eqref{eq:moments}, the bias of $\hat\theta$ is a linear functional of $m_1$ and $m_0$ with weights $w-f$ and $w-h$, and since both response functions take values in $[0,1]$, its largest absolute value over all data-generating processes is
\begin{equation}\label{eq:maxbias}
\bar b(a,b)=\tfrac12\Big(\int_0^1|w-f|\,du+\int_0^1|w-h|\,du\Big).
\end{equation}
The variance is also easy to bound. The term inside the braces in \eqref{eq:estimator} equals $a_k(Y-\tfrac12)$ for treated observations and $b_k(Y-\tfrac12)$ for untreated ones, so that its second moment, and therefore its variance, is at most $\{a_k^2p_k+b_k^2(1-p_k)\}/4$. The bound is attained in every arm by the same data-generating process, in which $Y(0)=Y(1)=V$ for a variable $V$ that is equal to zero or one with probability one half and is independent of $(U,Z)$. In that process both response functions are equal to one half, the term has mean zero and its second moment equals the bound. With independent sampling across individuals and arms, the worst-case standard deviation of $\hat\theta$ is $\sigma(a,b,n)=\{\sum_k s_k^2/n_k\}^{1/2}$ with $s_k^2=\{a_k^2p_k+b_k^2(1-p_k)\}/4$. Minimizing $\sigma$ over allocations that satisfy the budget gives $n_k\propto s_k/\sqrt{c_k}$ and $\sigma=\sum_k s_k\sqrt{c_k}/\sqrt{B}$, which is the familiar square-root rule for stratified sampling applied to the arms of the experiment.

I evaluate a design by the length of the bias-aware confidence interval that adds the worst-case bias to a normal critical value,
\begin{equation}\label{eq:criterion}
L(a,b)=2\,\bar b(a,b)+\frac{2z_{1-\alpha/2}}{\sqrt{B}}\sum_{k=1}^{K}\sqrt{c_k}\,s_k ,
\end{equation}
which is the length of the interval $\hat\theta\pm\{\bar b+z_{1-\alpha/2}\,\sigma\}$ evaluated at the worst-case variance. This additive interval is conservative, and for inference I use the shorter interval of \citet{armstrong2018optimal}, whose critical value comes from a folded normal distribution, but the additive length keeps the design problem convex and simple. The criterion is convex in the coefficients, because the bias term is an $L_1$ norm of an affine function and each $s_k$ is a Euclidean norm of $(a_k\sqrt{p_k},b_k\sqrt{1-p_k})/2$. For a fixed set of candidate propensities, the problem of choosing the arms, the allocation and the estimator therefore reduces to a second-order cone program in $(a,b)$. The coefficients and the allocation are different objects, which matters when I describe continuous designs. The coefficients form signed measures that can change sign across propensities, while the allocation is a positive measure, and an arm receives observations in proportion to $s_k/\sqrt{c_k}$, so that it is used when its coefficients are different from zero. In the numerical solutions I call an arm active when its share of the budget is above a small tolerance. In the applications I solve the program with a grid of candidate propensities on the attainable support, and I write $\tau=z_{1-\alpha/2}/\sqrt{B}$ for the scaled critical value, so that the statistical term in \eqref{eq:criterion} is $\tau\sum_k\sqrt{c_k}\{a_k^2p_k+b_k^2(1-p_k)\}^{1/2}$. The criterion is a design objective, while the coverage of the interval that it describes depends on the normal approximation and on how the propensities are obtained, which I study in the next section.

When the budget grows, the statistical term in \eqref{eq:criterion} disappears and the length converges to the worst-case width of the best attainable support, so that the design problem becomes the approximation problem of Proposition~\ref{prop:width}, and in the mean-only model the restriction $a_k=b_k$ is the same restriction that appears in that proposition. When the budget is small, estimators with large coefficients have a large statistical term, and the optimal estimator may accept some bias in exchange for smaller coefficients. The unbiased estimator, when it exists, is a feasible choice, so the optimal design is never worse than the best unbiased design with the same support. In practice I compare the optimal design with two benchmarks. The first is the direct experiment, which randomizes between the policies that define the target and estimates $\theta$ by a difference in mean outcomes, and the second is the minimum-bias design, which first chooses the support and the coefficients to minimize \eqref{eq:maxbias} and then allocates the budget optimally.

The same formulation extends to a family of targets $\{w_t\}$ that share one experiment, when the researcher does not know in advance which policy will be decided. In that case each target has its own coefficients and the allocation is common, so that the joint problem is not convex in $(a,b,n)$. However, write the length of target $t$ as $L_t=2\bar b_t(a_t,b_t)+2z_{1-\alpha/2}\sigma_t$, with $\sigma_t^2=\sum_ks_{tk}^2/n_k$, and for a candidate length $\ell$ introduce a scale $\kappa_t>0$ and the scaled coefficients $(\tilde a_t,\tilde b_t)=\kappa_t(a_t,b_t)$. The conditions
\[
\kappa_t\ell-2\kappa_t\,\bar b_t(\tilde a_t/\kappa_t,\tilde b_t/\kappa_t)\ge 2z_{1-\alpha/2},\qquad \sum_{k}\frac{\tilde s_{tk}^2}{n_k}\le 1,
\]
where $\tilde s_{tk}$ is $s_k$ evaluated at the scaled coefficients, are convex in $(\tilde a_t,\tilde b_t,\kappa_t,n)$, because the first condition subtracts the perspective of the convex bias from a linear term and the second condition is a sum of quadratic-over-linear terms. Any solution gives $\sigma_t\le1/\kappa_t$ and therefore $L_t\le\ell$, and a design with $L_t\le\ell$ and $\sigma_t>0$ satisfies them with $\kappa_t=1/\sigma_t$. When $\sigma_t=0$ they hold with a large enough $\kappa_t$ for every length above $L_t$, so that the transformation preserves the infimum of the largest length for a given budget. The smallest budget that achieves the length $\ell$ is then the value of a convex program, and a bisection on $\ell$ gives the design that minimizes the largest length in the family. This design controls the length of each interval separately, and it does not give intervals with simultaneous coverage for the whole family, which would require a larger critical value.

\section{Analytical results}\label{sec:results}

With equal costs and an experiment that can reach every propensity, the design problem for $w(u)=u$ has a closed-form solution. Let $q=1-\tau$ and $A=(1-\tau)/(1+\tau)$.

\begin{proposition}\label{prop:equalcost}
Suppose that $c_k=1$ for every arm, that every propensity in $[0,1]$ is attainable and that $0<\tau\le 1/3$. Then an optimal design in the full model uses the approximating functions $h(u)=u$ and
\[
f(u)=u \ \text{ for } u\le A,\qquad f'(u)=\frac{q-u}{\sqrt{u(u-q^2)}}\ \text{ for } u>A ,
\]
The treated coefficients form a signed measure with density $-f'(p)$ on $[0,1)$ and an atom of size $f(1)$ at $p=1$, and the untreated coefficients have density $-1$. The optimal allocation has density proportional to $\{p\,f'(p)^2+1-p\}^{1/2}$ on $[0,1)$ and puts mass proportional to $f(1)$ on $p=1$.
\end{proposition}

In the dual of \eqref{eq:criterion}, the variables are two functions $F$ and $G$ on $[0,1]$ with slopes bounded by one in absolute value, and the cone constraint requires $F(p)^2/p+G(p)^2/(1-p)\le\tau^2$ at every candidate propensity. The pair $F(p)=-\tau p$ and $G(p)=\tau(1-p)$ for $p\le A$, and $F(p)=p-q$ and $G(p)=(1-p)\{1-q^2/p\}^{1/2}$ for $p>A$, satisfies all the constraints with equality on the support of the design, and it satisfies complementary slackness with the coefficients implied by $f$ and $h$, so that primal and dual values coincide, as I show in Appendix~\ref{app:proofs}. In a numerical check with 101, 201 and 401 candidate propensities, the value of the cone program approaches the analytical value from above, and the difference falls by half each time the grid doubles, for example from $0.3421$ to $0.3393$ against an analytical value of $0.3384$ when $B=100$.

In this solution the design uses a continuum of propensities, so that it avoids the floor that Proposition~\ref{prop:width} implies for any fixed number of arms. Also, the untreated side is approximated exactly while the treated side is bent below the weight at high values of $u$, which means that the optimal estimator accepts bias where the weight is large and the treated moments are noisy. Finally, the atom at $p=1$, which corresponds to universal treatment, receives close to half of the budget. The gain with respect to the best unbiased design with a continuous support is 13.7 percent when $B=100$, 5.1 percent when $B=1{,}000$ and 0.6 percent when $B=100{,}000$, so that with equal costs most of the improvement over a design with few arms comes from the support and not from accepting bias.

With the cost function $c(p)=1+9p^2$, which makes an arm with universal take-up ten times as expensive as a control arm, accepting bias matters much more, and the gain of the optimal design over the best unbiased design is 39 percent when $B=100$, 25 percent when $B=300$ and 15 percent when $B=1{,}000$. The composition of the design also changes, because the arm at $p=1$ disappears when the budget is small. In the numerical solutions it receives no budget when $B=100$ and close to half of the budget when $B=300$. A simple sufficient condition explains why the universal-treatment arm can be dropped. An atom of size $a_1$ at $p=1$ adds $\tau\sqrt{c(1)}\,|a_1|$ to the statistical term in \eqref{eq:criterion}, and removing it changes $f$ by at most $|a_1|$ on $[0,1)$, so that it increases the bias term by at most $|a_1|$. Therefore, whenever $\tau\sqrt{c(1)}>1$, removing an atom with $a_1\ne0$ strictly reduces the length, so that no optimal design uses universal treatment, in both the full and the mean-only model. In the numerical solutions the two models do not drop the atom at the same budget, however, and for budgets between their thresholds the full model abandons universal treatment while the mean-only model keeps it. Observing treatment status separately from the outcome reduces the length by between 2 and 5 percent with equal costs, and by between 12 and 16 percent with the convex cost function when the budget is 50 or 100.

When the target is a contrast between policies that can be implemented as experimental arms, the natural benchmark is the direct experiment that randomizes between those policies. For two propensities $l<r$ and the weight $w(u)=\mathbf{1}\{l<u<r\}$, the direct estimator has coefficients of one and minus one on the two arms, no bias and, with equal costs, a length of $2\tau$, but this estimator is not always optimal.

\begin{proposition}\label{prop:direct}
With equal costs and the weight $w(u)=\mathbf{1}\{l<u<r\}$, the direct experiment is not optimal in the full model when $r-l<\tau(l+r)$ or when $r-l<\tau(2-l-r)$.
\end{proposition}

To see this, multiply the treated coefficients of the direct estimator by $1-\varepsilon$ and keep the untreated coefficients. The bias term becomes $\varepsilon(r-l)$, while the statistical term becomes $\tau[\{l(1-\varepsilon)^2+1-l\}^{1/2}+\{r(1-\varepsilon)^2+1-r\}^{1/2}]$, so that the derivative of the length at $\varepsilon=0$ is $(r-l)-\tau(l+r)$. Reducing the untreated coefficients instead gives the second condition. For example, with $l=0.8$, $r=0.9$ and $\tau=0.08$, the direct experiment has a length of $0.16$ while the design with $\varepsilon=0.5$ has a length of $0.146$. The condition says that the direct experiment loses when the two policies generate similar propensities and the budget is small. The direct estimator does not become noisier in that case, but the weight covers a narrow margin, so that shrinking the coefficients adds little bias while it reduces the statistical term of both arms. In the opposite case the direct experiment is hard to improve. In a calibration to the water-filter experiment of \citet{berry2020eliciting}, which treats the take-up curve implied by the bids as known, for three contrasts between price policies and budgets between one half and four times the budget of the original experiment, the optimal design over 41 candidate prices puts all the budget on the prices that appear in the policy contrast and coincides with the direct experiment, even when one of the two policies is a mixture of three prices.

When the experiment can only generate propensities in an interval $[l,r]$, the average treatment effect, the effect on individuals who never take the treatment and the per-capita effect of universal take-up all have weights that are constant on the attainable support, and for these targets the design problem has a simple solution.

\begin{proposition}\label{prop:endpoints}
Suppose that the attainable propensities are $[l,r]$, that both endpoints are attainable, that $w$ is constant on $(l,r)$ and arbitrary outside this interval, and that the cost function is positive and concave on $[l,r]$. Then, in both the full and the mean-only model, there is an optimal design that uses only the propensities $l$ and $r$.
\end{proposition}

The proof moves the coefficients of each interior arm $p$ to the two endpoints, with shares $(r-p)/(r-l)$ and $(p-l)/(r-l)$. This leaves the approximating functions unchanged outside $(l,r)$ and replaces them inside $(l,r)$ by their averages over the interval, which cannot increase the approximation error because the weight is constant there. The statistical term does not increase either, because the cost-weighted standard deviation of an arm is concave in its propensity when the cost is concave, so that splitting an arm between the endpoints never costs more than keeping it. The argument applies interval by interval, so that for a weight that is constant between a finite number of attainable points there is an optimal design that only uses those points and the endpoints of the attainable support. In a numerical check with two supports, three targets of this form, equal, concave and convex costs and three budgets, the design over 101 candidate propensities coincides with the design that uses only the endpoints whenever costs are equal or concave. With the convex cost function $1+9p^2$, the support $[0.2,0.8]$, the average treatment effect and $B=50$, interior arms reduce the length by 0.002, which shows that the concavity condition cannot simply be dropped. For targets of this form, there is an optimal encouragement experiment with two arms at the extremes of the attainable support when costs are concave, although the allocation between the two arms still has to be chosen.

\begin{figure}[H]
\centering
\caption{Optimal allocation of the budget}\label{fig:alloc}
\begin{subfigure}[t]{0.48\textwidth}\centering
\caption{$w(u)=u$, support $[0,1]$, equal costs}
\includegraphics[width=\textwidth]{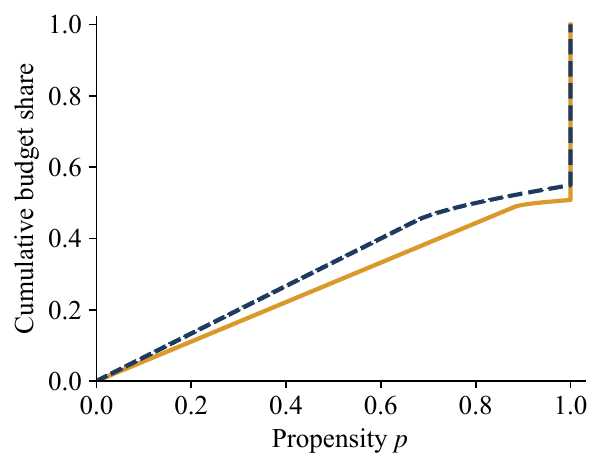}
\includegraphics[scale=0.7]{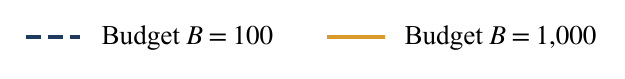}
\end{subfigure}\hfill
\begin{subfigure}[t]{0.48\textwidth}\centering
\caption{$w(u)=u$, support $[0,1]$, cost $1+9p^2$}
\includegraphics[width=\textwidth]{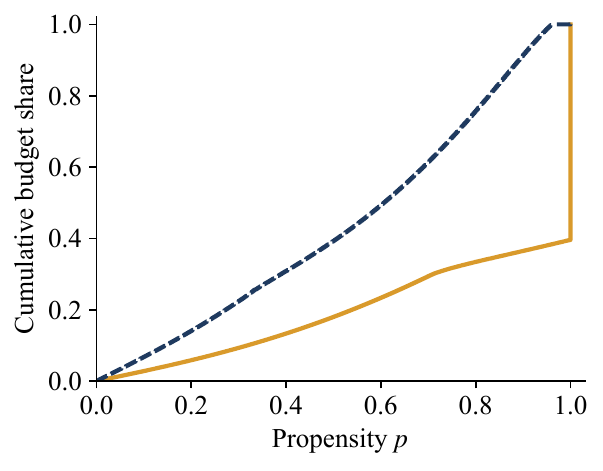}
\includegraphics[scale=0.7]{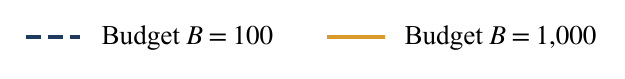}
\end{subfigure}

\vspace{0.5em}
\begin{subfigure}[t]{0.48\textwidth}\centering
\caption{$w(u)=u$, support $[0,0.7]$, equal costs}
\includegraphics[width=\textwidth]{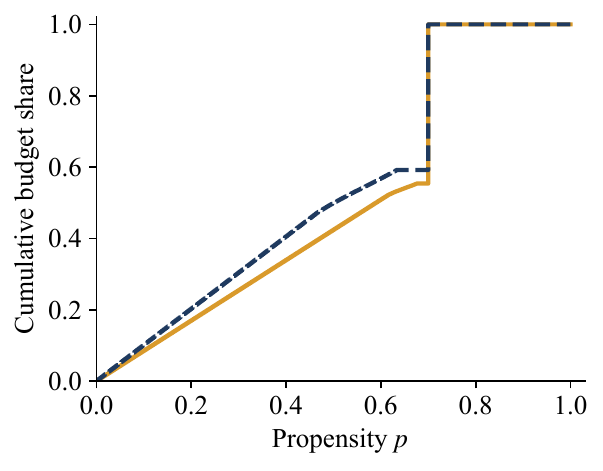}
\includegraphics[scale=0.7]{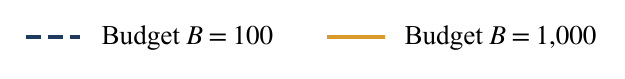}
\end{subfigure}
\begin{minipage}{0.95\textwidth}
\vspace{0.5em}
\footnotesize Notes. Cumulative share of the budget spent on propensities up to $p$ in the design that minimizes the criterion in equation \eqref{eq:criterion}, full model and a 95 percent critical value, computed over 401, 401 and 281 equally spaced candidate propensities. Large jumps represent concentrations of the budget at individual arms, flat stretches within the attainable support are regions without arms, and rising stretches show the budget distributed over many neighboring propensities. Shares are shares of spending, so that with the cost $1+9p^2$ an arm near $p=1$ receives a larger share of the budget than of the participants.
\end{minipage}
\end{figure}

When the attainable support is restricted at the top, the direct experiment for $w(u)=u$ does not exist and the value of observing treatment status is large. Figure~\ref{fig:alloc} compares three optimal designs for $w(u)=u$. With full support and equal costs the design spreads the budget over a continuum of propensities and puts 45 percent of it on universal treatment when $B=100$ and 49 percent when $B=1{,}000$, as in Proposition~\ref{prop:equalcost}. With the cost $1+9p^2$ the design drops universal treatment when $B=100$ and spreads the budget over many lower propensities, while with $B=1{,}000$ universal treatment returns and receives 60 percent of the budget, so that a larger budget makes the expensive arm worth its cost again. When the largest attainable propensity is $H=0.7$ the design changes shape. It has three parts, a continuum of arms from zero to a cutoff, an interval without any arm between the cutoff and $H$, and an atom at $H$ that receives 41 percent of the budget when $B=100$ and 45 percent when $B=1{,}000$, and Table~\ref{tab:gap} in Appendix~\ref{app:numerical} reports the same structure for other values of $H$ and of the budget, with between 35 and 48 percent of the budget at $H$. The atom plays the role of universal treatment in Proposition~\ref{prop:equalcost}, because the arm at $H$ isolates the untreated response of the individuals who never take the treatment. The arms just below $H$ would reveal additional integrals of the response functions in their cells, but at these budgets the reduction in worst-case bias that they bring does not compensate their statistical cost.

The structure can be written in closed form up to one scalar equation. For $q\in(0,H)$, let $A=q/(1+\tau)$, $J(p)=\{(1-p)[\tau^2-(p-q)^2/p]\}^{1/2}$, $g=J(H)$, $R=H+g$, $k=(1+H-g)/2$ and $v(p)=-(1-p)(p-q)/\{p\,J(p)\}$, and define
\[
T=\frac{q^2}{H(\tau^2+1+2q-2R)},\qquad f_T=A+\int_A^Tv(p)\,dp .
\]

\needspace{10\baselineskip}
\begin{proposition}\label{prop:gap}
Let $w(u)=u$, let costs be equal, let the attainable support be $[0,H]$ with $H<1$, and let $0<\tau\le1$. Suppose that $q$ solves $H\,g\,f_T=(1-H)(H-q)(k-T)$ and that $0<A<T<H\le k<1$, $g>0$, $f_T>0$, $J>0$ and $v<1$ on $(A,T]$, and $J'(T)\ge-1$. Then the design with treated coefficients of density $-1$ on $(0,A)$ and $-v$ on $(A,T)$ and an atom $f_T$ at $H$, and untreated coefficients of density $-1$ on $(0,T)$ and an atom $-(k-T)$ at $H$, is optimal in the full model, and every optimal design puts no coefficients on the interval $(T,H)$.
\end{proposition}

The proof in Appendix~\ref{app:proofs} builds a dual pair that certifies the design, and the last statement comes from the fact that the cone constraint of that dual pair is strictly slack on $(T,H)$, so that no optimal design can use those propensities. The proposition is conditional because I do not have a proof that the scalar equation has an admissible solution for every $H$ and every budget. For the nine cases of Table~\ref{tab:gap} it has exactly one solution in $(0,H)$, which satisfies all the conditions, and the length that it gives agrees with the numerical solution up to the discretization, for example $0.6522$ against $0.652$ when $H=0.5$ and $B=50$, with the same budget share at $H$. Between budgets of 100 and 1{,}000 the cutoff moves toward $H$ and the interval without arms becomes shorter, although the gap is not monotone in the budget, as the case $H=0.5$ shows. On the other hand, for $H=0.5$ an optimal mean-only design uses only the control arm at $p=0$, puts no budget on $H$, and, when costs do not decrease with the propensity, its length does not depend on the cost of the other arms. Across budgets between 50 and 10{,}000 and values of $H$ between 0.5 and 0.9, the full model is between 19 and 43 percent shorter than the mean-only model with equal costs, and the gap grows with the budget toward the difference in identification described in Section~\ref{sec:identification}.

\section{Inference for Experimental Designs}\label{sec:inference}

The criterion \eqref{eq:criterion} describes the interval $\hat\theta\pm\{\bar b+z_{1-\alpha/2}\,\bar\sigma\}$, where $\bar b$ and $\bar\sigma$ are the worst-case bias and standard deviation of the design that is actually run. Its coverage depends on three things that the design problem does not settle, which are the normal approximation, the integer sample sizes of a real experiment and the fact that the propensities are usually estimated. I treat them in this order. When the propensities are known, the design and the estimator are specified before the experimental data are observed, and when they are unknown the researcher may use an independent pilot to choose them for the main experiment.

For the normal approximation, consider a sequence of designs indexed by the budget, with coefficients $(a_k,b_k)$, sample sizes $n_k$ and known propensities that may all change with $B$. Let $r_k=\max(|a_k|,|b_k|)$ and define the largest relative influence of one observation as $\Delta_B=\max_{k:\,n_k>0} r_k/(n_k\bar\sigma_B)$, where $\bar\sigma_B$ is the worst-case standard deviation of the design.

\begin{proposition}\label{prop:coverage}
Suppose that observations are independent, that the potential outcomes take values in $[0,1]$, that the propensities are known and that the design is fixed before the outcomes are observed. If $\Delta_B\to 0$, then
\[
\liminf_{B\to\infty}\ \inf_{P}\ \Pr\nolimits_P\Big\{\theta(P)\in\big[\hat\theta_B-\bar b_B-z_{1-\alpha/2}\bar\sigma_B,\ \hat\theta_B+\bar b_B+z_{1-\alpha/2}\bar\sigma_B\big]\Big\}\ge 1-\alpha ,
\]
where the infimum is over all data-generating processes that satisfy the assumptions of Section~\ref{sec:identification}.
\end{proposition}

The condition $\Delta_B\to 0$ says that no single observation has a large weight in the estimator, which holds when the coefficients are bounded, every active arm receives a number of observations that grows with the budget and the propensities of the active arms stay away from zero and one. Without the last condition the weight of a single observation can grow even with bounded coefficients, because an arm whose propensity goes to zero has a variance that goes to zero, so I report $\Delta_B$ for the designs that I run. The uniformity matters here because the data-generating process that attains the worst-case bias need not be the one that attains the worst-case variance, so that a pointwise argument for each process is not enough. The interval also has a version that holds in finite samples without the normal approximation. Each observation in arm $k$ contributes a term with range $r_k/n_k$ to the estimator, so that Hoeffding's inequality gives the interval $\hat\theta\pm\{\bar b+(\tfrac12\log(2/\alpha)\sum_k r_k^2/n_k)^{1/2}\}$, which has coverage of at least $1-\alpha$ for every budget and every data-generating process. Bernstein's inequality uses the worst-case variance instead of the ranges and gives the radius $Mx/3+(2\bar\sigma^2x+M^2x^2/9)^{1/2}$ with $x=\log(2/\alpha)$ and $M=\max_k r_k/n_k$, and because both radii are fixed before the data are drawn, the smaller of the two keeps the same guarantee. With individual randomization the arm sizes are random, but each observation is then an independent draw of the arm and of the outcome, so that both bounds apply with the range $\max_k r_k/(n\rho_k)$ of a single term. This interval is longer, and I report it to show how much of the length comes from the normal approximation. Since the worst-case bias of the design is known, the critical value can also be chosen as in \citet{armstrong2018optimal}, with the half-length $\chi_\alpha(\bar b/\bar\sigma)\,\bar\sigma$, where $\chi_\alpha(t)$ is the $1-\alpha$ quantile of the absolute value of a normal variable with mean $t$ and variance one. This interval is shorter than the one in the proposition, and it has the same asymptotic guarantee because its coverage in the normal limit falls as the bias grows and as the variance grows, so that it is smallest at the pair $(\bar b,\bar\sigma)$ even when no single process attains both (Lemma~\ref{lem:akcoverage}).

In the applications of Section~\ref{sec:applications} the households of a compound or of a coverage area are not independent, because they share prices, information and water sources. If the units of inference are independent of each other and any dependence is allowed within a unit, the estimator is a sum of independent unit terms, and the arguments above apply to these terms, conditionally on the allocation and on the pilot when there is one, with the model of Section~\ref{sec:identification} maintained. Let $n_{gk}$ be the number of observations of unit $g$ in arm $k$ and $s_k$ the bound on the standard deviation of the contribution of one observation of arm $k$ before division by $n_k$, maximized over the band of arm $k$ when there is a pilot. The term of unit $g$ has range at most $R_g=\sum_kn_{gk}r_k/n_k$ and, by Minkowski's inequality, standard deviation at most $q_g=\sum_kn_{gk}s_k/n_k$, so that $\bar\sigma_{\mathrm{cl}}=(\sum_gq_g^2)^{1/2}$ bounds the standard deviation of the estimator. Proposition~\ref{prop:coverage} and Lemma~\ref{lem:akcoverage} then hold with $\bar\sigma_{\mathrm{cl}}$ in place of $\bar\sigma$ and with $\Delta_{\mathrm{cl}}=\max_gR_g/\bar\sigma_{\mathrm{cl}}\to0$ in place of $\Delta_B\to0$. The finite-sample interval needs no such condition, and it uses $\sum_gR_g^2$ in place of $\sum_kr_k^2/n_k$ in Hoeffding's inequality and $\max_gR_g$ in place of $M$ in Bernstein's inequality, with $\bar\sigma_{\mathrm{cl}}$ as the bound on the standard deviation. The condition on $\Delta_{\mathrm{cl}}$ is asymptotic, and Appendix~\ref{app:numerical} gives an example with 20 units of equal size and $\Delta_{\mathrm{cl}}=0.45$ in which the interval of \citet{armstrong2018optimal} has exact coverage of 0.923 at the nominal level of 0.95, because the estimator takes only 21 values, while the finite-sample interval keeps its guarantee. For this reason I report both intervals in the applications, together with $\Delta_{\mathrm{cl}}$.

The continuous designs of Section~\ref{sec:results} cannot be run as a finite number of arms with a fixed number of observations each, but they can be implemented by randomizing the incentive at the individual level. Suppose that each participant receives a propensity $P_i$ drawn independently from a distribution with density $\rho$ with respect to a measure $\nu$ that contains the continuous part and the atoms of the design, and consider the estimator
\[
\hat\theta=\frac1n\sum_{i=1}^n\frac{a(P_i)D_i(Y_i-\tfrac12)+b(P_i)(1-D_i)(Y_i-\tfrac12)}{\rho(P_i)} ,
\]
where $a$ and $b$ are the densities of the coefficient measures with respect to $\nu$. Its expectation is the same as that of the estimator in \eqref{eq:estimator}, so that its worst-case bias is \eqref{eq:maxbias}, and its worst-case variance is $\int v(p)/\rho(p)\,d\nu(p)/(4n)$ with $v(p)=p\,a(p)^2+(1-p)b(p)^2$, attained by the same process as before. Under an expected budget $n\int c\,\rho\,d\nu\le B$, the Cauchy--Schwarz inequality gives the optimal density $\rho(p)\propto\{v(p)/c(p)\}^{1/2}$, which is the continuous version of the allocation in Section~\ref{sec:design}, and the resulting standard deviation is the one in \eqref{eq:criterion}. Individual randomization also avoids the problem that, with a small budget, rounding the optimal allocation of a fine grid leaves many arms without observations.

The designs of Section~\ref{sec:results} minimize a conservative criterion that adds the worst-case bias of an affine estimator to its worst-case standard deviation, and this does not by itself show that they are good designs, because a nonlinear estimator or a different confidence procedure could give shorter intervals with another design. For the targets that matter most under restricted support, I now derive a lower bound on the length of any honest interval and show that explicit designs attain it. Let $W$ be the infimum of the worst-case width of the identified set over finite designs on the attainable support. Say that a confidence procedure is uniformly asymptotically honest when its coverage over all data-generating processes of Section~\ref{sec:identification} is at least $1-\alpha$ in the limit, that its length is bounded by $L_B$ when the probability that it is longer than $L_B$ vanishes uniformly over these processes, and that a design is nonadaptive when its propensities and sample sizes are fixed, or drawn independently of the data, before any treatment or outcome is observed.

\begin{theorem}\label{thm:frontier}
Suppose that $0<\alpha<1/2$, that the propensities are known, that the researcher observes the treatment status and the outcome of independent participants, and that the cost is positive, bounded and concave on a fixed attainable support $[l,r]$. Let the target be either a step weight whose discontinuities in the interior of $[0,1]$ all lie in $[l,r]$, or $w(u)=u$ with $l=0$ and $0<r=H<1$, and suppose that $W>0$. Then there is an explicit constant $M>0$, which depends only on the weight, the support and the cost, such that every nonadaptive design that satisfies the budget and every uniformly asymptotically honest confidence procedure with length bound $L_B$ satisfy
\[
\liminf_{B\to\infty}\sqrt B\,(L_B-W)\ge z_{1-\alpha}M .
\]
The bound is attained, with the interval of \citet{armstrong2020simple}, by a design with arms at $l$, $r$ and the discontinuities of the step weight, and for $w(u)=u$ by a design on $[0,H]$ that becomes dense as the budget grows and keeps a share of the participants at $H$ that stays bounded away from zero.
\end{theorem}

\begin{figure}[H]
\centering
\caption{The first-order minimax frontier}\label{fig:frontier}
\begin{subfigure}[t]{0.48\textwidth}\centering
\caption{Average effect, support $[0.035,0.355]$}
\includegraphics[width=\textwidth]{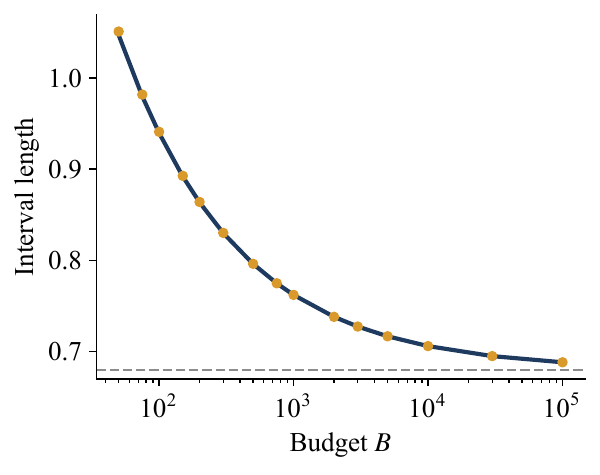}
\includegraphics[scale=0.7]{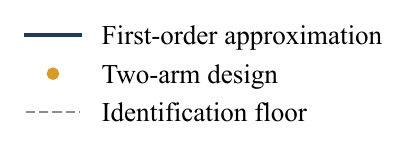}
\end{subfigure}\hfill
\begin{subfigure}[t]{0.48\textwidth}\centering
\caption{Convergence to the minimax constant}
\includegraphics[width=\textwidth]{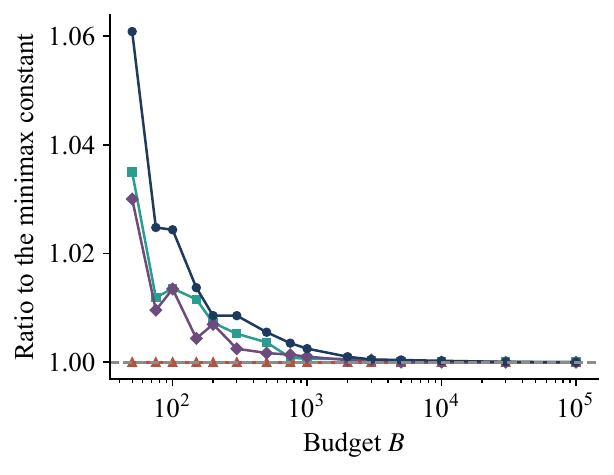}
\includegraphics[scale=0.7]{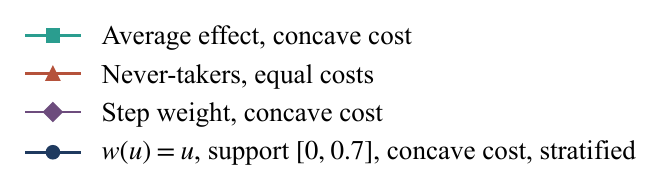}
\end{subfigure}
\begin{minipage}{0.95\textwidth}
\vspace{0.5em}
\footnotesize Notes. Panel (a) compares the first-order approximation $W+z_{1-\alpha}M/\sqrt B$ of Theorem~\ref{thm:frontier} with the length of the interval of \citet{armstrong2020simple} for the two-arm design with sample sizes rounded down, for the average treatment effect with the attainable support of Mwanza and equal costs, where $W=0.68$ and $M=1.58$. Panel (b) reports $\sqrt B(L_B-W)/(z_{1-\alpha}M)$, where $L_B$ is the length of that interval for the attaining node design, for the average treatment effect with attainable support $[0.2,0.8]$ and cost $1+3\sqrt p$, for the effect on individuals above 0.6 with attainable support $[0.1,0.6]$ and equal costs, and for a step weight with levels 0.5, 1, 2 and 1.5 on the cells defined by nodes at 0.1, 0.4 and 0.7 and cost $1+p-p^2/2$, and for the stratified design of Corollary~\ref{cor:stratified} with $w(u)=u$, support $[0,0.7]$ and cost $1+3\sqrt p$, whose length follows from its worst-case bias and variance without simulation. The budget axis is logarithmic and $\alpha=0.05$.
\end{minipage}
\end{figure}

For the average treatment effect, $W=l+1-r$ and $M=\sqrt{r\,c(r)}+\sqrt{(1-l)\,c(l)}$, and for $w(u)=u$, $W=(1-H^2)/2+(1-H)^2/4$ and $M=\int_0^H\sqrt{c}+\sqrt{c(H)}\{H^3+(1-H)^3/4\}^{1/2}$. Theorems~\ref{thm:minimax} and \ref{thm:minimaxu} in Appendix~\ref{app:minimax} give the constant for a general step weight, the allocation across arms and the proofs, and Corollary~\ref{cor:stratified} shows that for $w(u)=u$ the frontier is attained without discretization error by stratifying the random draws of the propensities, with a budget that holds in every realization. The lower bound does not restrict the estimator or the number of arms. The reason is that there is a direction in which to perturb the response functions such that no attainable arm, interior or not, provides more than $4c(p)$ units of information per observation about the perturbation, while the center of the identified set moves at rate $M$ for step weights, and at rates that converge to $M$ for $w(u)=u$. For step weights the arms of the attaining design are propensities at which this bound holds with equality, and for $w(u)=u$ this holds in the limit of a sequence of directions, so that the information bound and the allocation of Section~\ref{sec:design} are the two sides of the same problem. The critical value is $z_{1-\alpha}$ rather than $z_{1-\alpha/2}$ because the identified set keeps a positive width, which is also why the result does not extend in the same form to a point-identified target. Figure~\ref{fig:frontier} shows that the first-order approximation is already accurate at moderate budgets. For the average treatment effect with the support of Mwanza and equal costs, the interval of the two-arm design is within 0.002 of the frontier from a budget of 100 on, and for three step weights with equal or concave costs and for the stratified design of Corollary~\ref{cor:stratified} with $w(u)=u$, support $[0,0.7]$ and cost $1+3\sqrt p$, the ratio of $\sqrt B(L_B-W)$ to $z_{1-\alpha}M$ is at most 1.061 at a budget of 50 and below 1.003 from a budget of 1{,}000 on. The theorem concerns the designs that attain it and not every solution of the problems of Section~\ref{sec:results}. The interval with the critical value $z_{1-\alpha/2}$ of Proposition~\ref{prop:coverage} has a larger first-order constant, the design with a gap in Figure~\ref{fig:alloc} minimizes the criterion at a fixed budget and answers a different question, and the designs computed with the convex cost $1+9p^2$ are outside the theorem, which uses the concavity of the cost. The theorem concerns the length that a researcher can guarantee before observing the data, and it does not rule out intervals that are much shorter for particular distributions of the observed outcomes. Section~\ref{sec:applications} compares the two in experiments that have already been conducted. The theorem also says nothing about the expected length of intervals of random length, which is the criterion of \citet{pitman2026optimal}, about adaptive designs, or about estimated propensities, which I turn to next.

When the researcher has to learn the propensities before choosing the design, I use an independent pilot whose observations do not enter the main estimator. When the pilot records only the incentives and the treatment decisions, the frontier of Theorem~\ref{thm:frontier} also bounds the length of these two-stage procedures, as Appendix~\ref{app:minimax} shows. Suppose that the pilot gives intervals $|\hat p_k-p_k|\le\varepsilon_k$ that hold simultaneously with probability at least $1-\gamma$. Because $\int_0^1|\mathbf{1}\{u<p_k\}-\mathbf{1}\{u<\hat p_k\}|\,du=|p_k-\hat p_k|$, a design computed at the estimated propensities has a worst-case bias of at most $\bar b(\hat p)+\tfrac12\sum_k(|a_k|+|b_k|)\bar\varepsilon_k$ on that event, where $\bar\varepsilon_k$ is the distance from $\hat p_k$ to the farther end of its interval after intersecting it with $[0,1]$, and its worst-case variance is bounded by evaluating $p\,a_k^2+(1-p)b_k^2$ at the end of each interval where it is largest. Using these bounds in the interval with the critical value $z_{1-(\alpha-\gamma)/2}$, or with the corresponding critical value of \citet{armstrong2018optimal}, keeps the coverage guarantee of Proposition~\ref{prop:coverage} at level $1-\alpha$, provided that the relative influence $\Delta_B$ of the design chosen after the pilot goes to zero uniformly in probability. The finite-sample interval with Bernstein's inequality at level $\alpha-\gamma$ does not need this condition, since its coverage given the pilot is at least $1-\alpha+\gamma$ whenever the band contains the true propensities. This bound charges the largest error to every arm at the same time, and it can be replaced by a certified bound on the worst-case bias over the set $\mathcal C$ of propensities that lie in their intervals and are ordered as the incentives, which I compute by dynamic programming on a grid with a margin for the grid error, as described in Appendix~\ref{app:numerical}. The same computation gives a third option, which is to choose the design itself against the whole set of propensities, minimizing the sum of twice this certified bias and the robust standard deviation term, and the interval of this design uses the certified bias, so that its coverage does not depend on the convergence of the solver. When the target weight does not depend on the propensities, as for $w(u)=u$, the pilot leaves no uncertainty about the parameter itself, although the correction can still be large because it is multiplied by the coefficients of the design. For normalized targets such as the effect on individuals who already take the treatment the parameter also moves, since the weight $\mathbf{1}\{u<a\}/a$ changes by $2|a-\hat a|/\max(a,\hat a)$ in $L_1$ when the share $a$ is estimated. Because $|m_1-m_0|\le1$, the bias bound must then add $\sup_{p\in\mathcal C}\|w_p-w_{\hat p}\|_1$, and this term matters when $a$ is close to zero. The pilot is needed because the band is used to choose the coefficients. If the design and the coefficients are fixed in advance, a band computed from the main sample with level $\gamma$ also works, because on the event that it covers the propensities the robust bounds on bias and variance dominate those at the true propensities, and the union of the two failure events has probability at most $\alpha$ without any independence between the band and the estimator. Choosing the coefficients against that same band is not covered by this argument.

I checked the coverage of the three intervals with a simulation that fixes each design before any outcome is drawn, for five designs, budgets between 50 and 10{,}000 and twelve data-generating processes that include those with the largest variance and the largest bias in each direction, and Appendix~\ref{app:numerical} describes the designs and the processes. How the design is implemented matters when the budget is small. If the optimal allocation over 101 candidate propensities is rounded down to integer sample sizes, most arms receive no observation, and with a budget of 50 the design for the running example keeps a single arm and gives an interval of length 0.96, close to the length 1 of the trivial interval, while individual randomization and the implementation that stratifies the draws of the propensities give 0.41. With a budget of 1{,}000 the five implementations that I compare in Appendix~\ref{app:numerical} give lengths within 0.004 of each other.

The coverage results agree with the asymptotic guarantees except in some small samples. The smallest coverage of the interval of Proposition~\ref{prop:coverage} is 0.944 and that of the interval with the critical value of \citet{armstrong2018optimal} is 0.937, and the largest departures from the nominal level occur when rounding leaves a single arm with few observations, which then carries the whole estimator. The finite-sample interval has coverage of at least 0.99 everywhere and is between 2 and 94 percent longer, so I use the interval of \citet{armstrong2018optimal} in the design comparisons when the relative influence $\Delta_B$ of the design is small, and I report the finite-sample interval next to it. Appendix~\ref{app:numerical} reports the coverage by design, budget and implementation.

In a second simulation the researcher chooses among 21 incentive levels without knowing the propensities of any level, including the extreme ones, spends 20 or 40 percent of the budget on a pilot and runs the design on the rest. The data-generating processes are fixed before any pilot, from the design that knows the propensities, and I repeat 50 pilots with 100 experiments after each, for the running example and for the chlorine target. If the design and its interval simply use the estimated propensities, the procedure is not reliable, even when the estimates are made monotone by isotonic regression. For the chlorine target the coverage over the fixed processes falls to 0.001 with the raw estimates and to 0.48 with the isotonic ones, because knowing the shape of the take-up curve does not control the error in the propensities at the ends of the support. The robust procedures have an observed coverage of at least 0.953 in every case, also when the processes are chosen against the design actually run. They differ in length. With a pilot of 20 percent spread over the 21 levels, each level has between 2 and 96 observations and the intervals for the propensities are wide. For the running example with a budget of 1{,}000, the correction that charges the largest error to every arm gives an interval of length 1.77, the certified bias over the ordered propensities gives 1.13, which is barely shorter than the trivial interval once it is intersected with the range of the parameter, and the design chosen against the whole set gives 0.71, while the design with known propensities gives 0.12. With a budget of 10{,}000 the three lengths are 0.67, 0.56 and 0.45, against 0.06. Replacing the normal approximation by Bernstein's inequality lengthens the interval of the robust design by between 1 and 8 percent, because most of its length comes from the uncertainty about the propensities.

The comparison that matters for the researcher is with an experiment that does not learn the propensities at all. Because the researcher observes the treatment, there are estimators whose worst-case bias and variance do not depend on the propensity of the arm in which they are used. With a single arm and the coefficients $a=1$ and $b=-1$, the worst-case bias for the average treatment effect is $1/2$ and the variance is $1/(4n)$ for every propensity, and with $a=1/2$ and $b=-1/2$ the worst-case bias for $w(u)=u$ is $3/8$ and the variance is $1/(16n)$. These estimators are in fact the best that the criterion allows without information on the propensities. For any weight with every cost equal to one and $\tau=z_{1-\alpha/2}/\sqrt B$, setting every propensity to zero and then to one shows that any coefficients have $2\bar b\ge\|w\|_1+\max\{g(A),g(C)\}$, where $A=\sum_ka_k$, $C=-\sum_kb_k$ and $g(x)=\int_0^1|w-x|$, while the standard deviation term of the criterion is at least $\tau\max(|A|,|C|)$, and a single arm with $a=x$ and $b=-x$ attains this bound for every propensity, so that the best design without information on the propensities solves
\begin{equation}\label{eq:nopilot}
\min_{x\in\mathbb{R}}\Big\{\|w\|_1+\int_0^1|w(u)-x|\,du+\tau|x|\Big\}.
\end{equation}
For a nonnegative weight a minimizer can be chosen nonnegative, so that the search can be restricted to $x\ge0$. The optimal choice is $x=1$ for the average treatment effect when $\tau<1$ and $x=(1-\tau)_+/2$ for $w(u)=u$, slightly below one half. These designs use the whole budget and need no band, their smallest coverage is 0.946 even when the processes are chosen against them, and the numerical design optimized against the band $[0,1]$ for every level reproduces their lengths up to the grid margin, 0.80, 0.78 and 0.76 for the running example and 1.10, 1.05 and 1.02 for the chlorine target at budgets of 300, 1{,}000 and 10{,}000.

I compare the procedures by the nominal length that the designs minimize. Among the budgets that I consider, a pilot over the levels first improves on the benchmark for the running example at a budget of 1{,}000, where the robust design has length 0.71 with a pilot of 20 percent and 0.64 with a pilot of 40 percent, and at a budget of 300 it is about one percent longer. For the chlorine target a pilot of 20 percent over the levels does not improve on the benchmark at any of these budgets, and a pilot of 40 percent gives a modest gain at a budget of 10{,}000, 0.99 against 1.02.

The pilot becomes much more useful when it elicits the willingness to pay of each participant, as in the bidding mechanism of the Ghana experiment, because then the whole take-up curve is a single distribution and a uniform band of the Dvoretzky-Kiefer-Wolfowitz type uses all pilot observations at every level. With the same number of pilot participants the half-width of the band, before it is intersected with $[0,1]$ and made monotone, is about six times smaller, and the robust design for the running example has length 0.56, 0.38 and 0.14 at the three budgets, which is shorter than the benchmark already at a budget of 300. For the chlorine target the same pilot is slightly worse than the benchmark at a budget of 300 and gives length 0.78 with a budget of 10{,}000, so the target also matters. This comparison assumes that eliciting the full willingness to pay costs the same as observing one decision and that the bids reveal the threshold that governs the actual purchase, which is a property of the mechanism and must be checked in each application. The value of learning the propensities therefore depends on the budget, on the information that each pilot observation provides and on the target, and with a small budget and a pilot that observes only decisions, a researcher who has to plan the experiment can do better with a design that does not need this information. After the experiment, the observed treatment decisions can be used together with the outcomes to estimate the identified set, which is what I do in Section~\ref{sec:applications}.

\section{Applications}\label{sec:applications}

The water-filter experiment of \citet{berry2020eliciting} in northern Ghana offers two designs of the same encouragement problem in the same population. One group of households received a take-it-or-leave-it offer at one of three prices, 2, 4 or 6 cedis, and another group bid for the filter in a Becker-DeGroot-Marschak mechanism with a price drawn at random from seventeen values between 0 and 12 cedis. I use the 786 households with children aged five or younger who were surveyed one month after the sale, with treatment defined as the purchase of the filter and the outcome as the share of the young children in the household with diarrhea in the previous two weeks, which is bounded between zero and one and has mean 0.13. In the take-it-or-leave-it group, take-up is 0.93, 0.46 and 0.19 at the three prices. In the bidding group it is one at prices of zero and 0.5 cedis, is between 0.40 and 0.53 at prices from 2.5 to 4 cedis, and is zero at every price of seven cedis or more except eight, where it is 0.05, so that the second design covers almost the whole range of propensities with about twenty households at each price, while the first leaves both tails without arms. The households live in 472 compounds that share water sources, the two mechanisms were assigned almost entirely by compound, and I treat compounds as independent while allowing any dependence within a compound.

The chlorine experiment of \citet{dupas2023expanding} in Malawi has the opposite feature, because adoption is low even when chlorine is free. In the two districts with a pure coupon arm, the share of households with residual chlorine in their stored water is 0.035 among controls and 0.36 among households that received free coupons in Mwanza, and 0.036 and 0.30 in Neno, pooling the two follow-up surveys, so that the experiment reaches only a short interval of propensities far from universal use. The experiment provides estimates of these two propensities but does not show which other propensities an incentive could reach, so in the design comparisons I treat the interval between them as the attainable support. Coupons were assigned to households within strata, and I follow the original study in the unit of inference, which is the household in Mwanza and the coverage area of a community health worker in Neno, with any dependence allowed within a unit and between the two observations of a household, so that the parameter is an average over household-periods. The outcome is the share of young children with diarrhea in the previous four weeks. In Mwanza the coupon raises chlorine use by 0.32 and reduces this share by 0.10, which implies an effect of $-0.33$ with a standard error of 0.06 for the households whose use of chlorine responds to the coupon, while in Neno the effect is $-0.07$ with a standard error of 0.08, and each follow-up separately gives $-0.33$ in Mwanza and $-0.06$ and $-0.09$ in Neno. The comparison of the pure coupon arm with the control arm avoids the promotion and the visits that the other arms add, but the causal reading of everything that follows requires, besides the independence of the coupon and the monotone response of Section~\ref{sec:identification}, that the coupon affect diarrhea only through the measured treatment. This may fail because chlorine is measured on the day of the visit while diarrhea refers to the previous four weeks, and because the coupons may also change other ways in which households treat their water.

I start with the question that a researcher faces once one of these experiments has been run, which is what the data say about the target. The design criterion of the previous sections is a worst case over all response functions, and it is the right object before the experiment because the researcher does not know which moments will be observed. After the experiment the observed moments determine the identified set, and its endpoints are simple functions of the means in each arm. With the arms ordered by the incentive before looking at the data, let $\hat p_k$, $\hat T_k$ and $\hat C_k$ be the means of $D$, $DY$ and $(1-D)Y$ in arm $k$. In the full model, the mass of $m_1$ on the cell $[p_{k-1},p_k]$ is $T_k-T_{k-1}$ and the mass of $m_0$ on $[p_k,p_{k+1}]$ is $C_k-C_{k+1}$, and the extreme response functions put this mass at the bottom or at the top of each cell. For the average treatment effect the bounds are $T_K-C_1-p_1$ and $T_K-C_1+1-p_K$, which only use the two extreme arms, and for $w(u)=u$ they are quadratic polynomials in the means of all arms, given in Appendix~\ref{app:proofs}. I evaluate these polynomials at the raw means, without imposing monotonicity or feasibility, so that they remain smooth when two propensities are equal, and I build an interval that contains the whole identified set with asymptotic probability at least $1-\alpha$ by subtracting $z_{1-\alpha/2}$ times a cluster-robust delta-method standard error from the lower bound and adding it to the upper bound. In the experiments with two or three arms, a cluster multiplier bootstrap, which recomputes the bounds at reweighted means, gives standard errors that agree to the second decimal. For the average treatment effect the two bounds are differences of means of variables between zero and one, so I also report a finite-sample interval that applies Hoeffding's inequality to the clusters of the two extreme arms, one side for each bound.

Figure~\ref{fig:expost} shows these intervals, Table~\ref{tab:expost} in Appendix~\ref{app:numerical} reports them, and they are much shorter than the procedures of Section~\ref{sec:inference} would suggest. In the take-it-or-leave-it group the estimated set for the average treatment effect is $[-0.25,0.01]$, with an interval of length 0.44 and a finite-sample interval of length 0.75, and in Mwanza the set is $[-0.21,0.47]$, with lengths of 0.79 and 0.96. The design that ignores the propensities gives 1.13 and 1.08 with the interval of \citet{armstrong2018optimal}, and 1.21 and 1.14 with the finite-sample interval, so that even with a guarantee that does not rely on a normal approximation the extreme arms shorten the interval by 38 and 16 percent. In Neno the finite-sample interval gains almost nothing, 1.26 against 1.27, because the variance and concentration bounds allow arbitrary dependence among the households of each of the 124 coverage areas. There are two different reasons behind these gains. For the average treatment effect the width of the identified set is $p_1+1-p_K$ whatever the response functions, so the gain does not come from a narrower set. It comes from estimating the propensities and the outcome moments of the extreme arms together, instead of bounding the bias over every propensity that the experiment could have produced. For $w(u)=u$ there is in addition a narrower set. A cell of length $d$ with known mass $\mu$ contributes $\mu(d-\mu)$ to the width, which is at most $d^2/4$, so that the width of the set falls short of its worst case by the sum of $(\mu-d/2)^2$ over the cells, and when diarrhea is rare the masses are far from half of each cell. At the estimated propensities the worst-case width is 0.25 in the take-it-or-leave-it group and 0.59 and 0.61 in Mwanza and Neno, while the estimated sets have width 0.15, 0.51 and 0.51, and the intervals have length 0.24, 0.55 and 0.54. The bidding group is different, because it has seventeen arms with about twenty households each and an outcome with mean 0.13. The sample analogue of the bounds for the average treatment effect collapses to the point $-0.10$, because nobody bought at a price of 12 cedis and everybody bought at a price of zero, but this does not mean that the population propensities are exactly zero and one, and the finite-sample interval, of length 0.89, is the one that accounts for it. In simulations with the same arm sizes and a take-up curve like the observed one, the delta and bootstrap intervals cover the identified set in only 83 to 91 percent of the samples, while in simulations with two arms like those of Mwanza, or with five arms of one hundred observations and tied propensities, they cover it in 94 to 95 percent. For $w(u)=u$ in the bidding group the raw moments are not even consistent with the model, since the estimated lower bound exceeds the upper bound by 0.01, and the finite-sample construction that bounds the remainder of the quadratic polynomial is not informative in any of the applications, so I do not report an interval for this target. None of the intervals in Figure~\ref{fig:expost} excludes zero, even in Mwanza, where the effect on the households whose use of chlorine responds to the coupon is large and precisely estimated.

\begin{figure}[H]
\centering
\caption{Inference after the experiment}\label{fig:expost}
\begin{subfigure}[t]{0.57\textwidth}\centering
\caption{Average treatment effect}
\includegraphics[height=4.8cm]{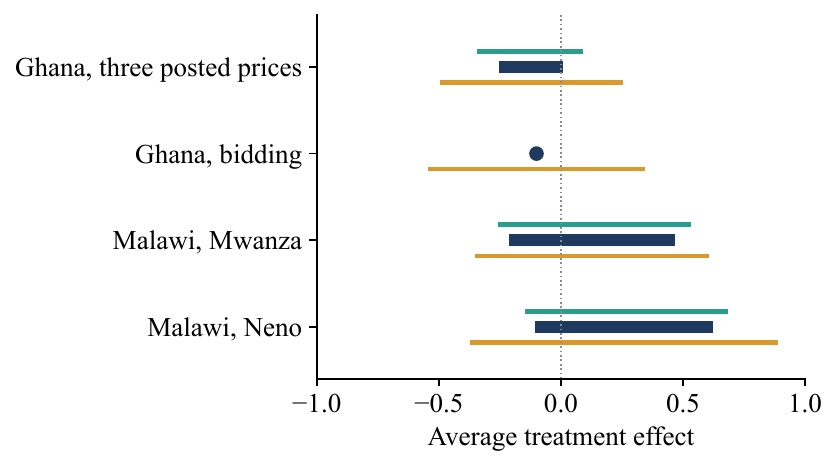}
\includegraphics[scale=0.7]{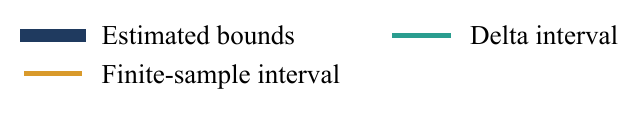}
\end{subfigure}\hfill
\begin{subfigure}[t]{0.41\textwidth}\centering
\caption{$w(u)=u$}
\includegraphics[height=4.8cm]{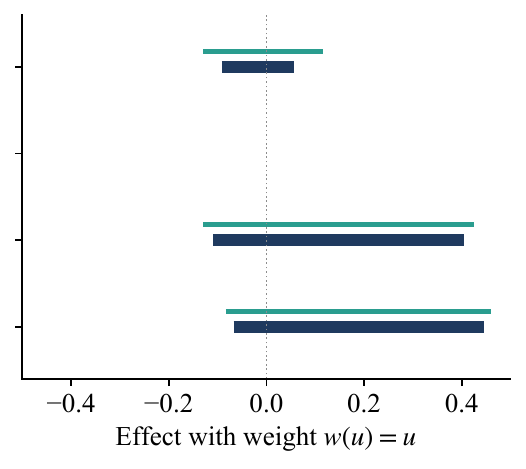}
\includegraphics[scale=0.64]{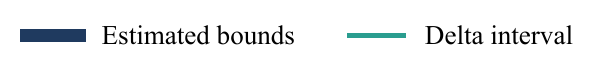}
\end{subfigure}
\begin{minipage}{0.95\textwidth}
\vspace{0.5em}
\footnotesize Notes. Estimated bounds evaluate the sharp bounds implied by the arm moments in the full model at the raw means of $D$, $DY$ and $(1-D)Y$ in each arm, and in the bidding group they collapse to a point for the average treatment effect. Under the maintained model assumptions, delta intervals cover the whole identified set with asymptotic probability at least 0.95, and finite-sample intervals guarantee coverage of at least 0.95 under independent clusters. In the bidding group the delta interval is omitted because it undercovers with arms of this size, and nothing is reported for $w(u)=u$ because the raw moments give a lower bound above the upper bound. Table~\ref{tab:expost} reports the numbers.
\end{minipage}
\end{figure}

The design question comes before the data, and here the bids allow a counterfactual in which the same budget is spent on different experiments. I take the share of bids above each price as the take-up function and treat it as known, so that every design, including one restricted to the three posted prices, is evaluated under the participation curve of the bidding mechanism, with a cost per household equal to a survey cost plus the expected subsidy and the budget of the original experiment. For the target $w(u)=u$, the design restricted to the three posted prices with the best allocation has a design criterion of 0.43, the best design with at most three prices reduces it by 26 or 28 percent, the randomization of the same number of households to each of the seventeen prices by 43 percent, and the optimal design by between 51 and 54 percent, depending on the survey cost. The optimal design spends about 55 percent of the budget at a price of zero, where every household buys and receives the largest subsidy, and spreads the rest over prices between 1 and 7 cedis, most of it between 1.5 and 3.5 cedis. For the average treatment effect the numerical solution concentrates the budget on the price of zero and the highest prices, consistent with the endpoint structure of Proposition~\ref{prop:endpoints}, although the calibrated cost need not be concave, and it is about 70 percent shorter than the design restricted to the posted prices. Table~\ref{tab:counterfactual} reports these designs. When the same experiment has to answer all 78 per-capita policy contrasts between prices from zero to six cedis, I choose one allocation of the households across the thirteen prices for all of them, with a survey cost of 5 cedis and the budget of the original experiment, so that the largest of the 78 criteria is as small as possible. The largest criterion is then 0.394 with an unbiased comparison of means at every price, 0.328 with an estimator that only uses the mean outcome at each price, and 0.314 with the estimator that uses the treated and untreated outcomes separately. Each of these lengths refers to the interval for one contrast, and covering the 78 contrasts at the same time would require a simultaneous coverage adjustment. Therefore most of the gain over the direct comparison comes from borrowing across prices, which is also available to a researcher who only records the outcome, and observing treatment status reduces the optimized criterion by a further 4 percent. The bids are not a substitute for purchases at a posted price, since at prices of 2, 4 and 6 cedis the share of bids at or above the price is 0.76, 0.32 and 0.12, while take-up in the take-it-or-leave-it group is 0.93, 0.46 and 0.19.

\begin{table}[H]
\centering
\caption{Ghana, counterfactual designs}\label{tab:counterfactual}
\begin{tabular}{lcccc}
\hline
 & \multicolumn{2}{c}{Survey cost 5 cedis} & \multicolumn{2}{c}{Survey cost 20 cedis} \\
Design & Criterion & Reduction (\%) & Criterion & Reduction (\%) \\
\hline
\multicolumn{5}{l}{\textit{$w(u)=u$}} \\
Posted prices 2, 4 and 6 & 0.427 &  & 0.426 &  \\
Best at most three prices & 0.316 & 26 & 0.306 & 28 \\
Seventeen prices, equal numbers & 0.243 & 43 & 0.243 & 43 \\
Optimal over 41 prices & 0.210 & 51 & 0.198 & 54 \\
\multicolumn{5}{l}{\textit{Average treatment effect}} \\
Posted prices 2, 4 and 6 & 0.492 &  & 0.493 &  \\
Best at most three prices & 0.146 & 70 & 0.145 & 71 \\
Seventeen prices, equal numbers & 0.252 & 49 & 0.252 & 49 \\
Optimal over 41 prices & 0.146 & 70 & 0.145 & 71 \\
\hline
\end{tabular}
\begin{minipage}{0.95\textwidth}
\vspace{0.5em}
\footnotesize Notes. Design criterion of equation \eqref{eq:criterion} with a 95 percent critical value, under the take-up curve implied by the bids, which is treated as known, and the budget of the original experiment. The cost of a household is the survey cost plus the expected subsidy. Reductions are relative to the posted prices with the best allocation. The bias bounds are computed exactly, and the designs with at most three prices and the optimal designs choose among the same 41 prices, from zero to 20 cedis in steps of 0.5. Equal numbers assign the same number of households to each price. For $w(u)=u$ the best three prices are 0, 2.5 and 4.5 cedis and the optimal design spends 57 and 53 percent of the budget at a price of zero. For the average treatment effect the best design with at most three prices uses only the price of zero and a price at which no household buys, and coincides with the optimal design, which spends 70 and 59 percent of the budget at a price of zero.
\end{minipage}
\end{table}

In Malawi, observing chlorine use matters more than adding arms for the targets that I consider next. At the observed moments, the identified set for the average treatment effect has width 0.68 in Mwanza and 0.73 in Neno when the treated and untreated outcomes are used separately, against 0.82 and 0.87 when only the mean outcome is used, which is a statement about identification. For design, the average treatment effect, the effect on households that never use chlorine and the effect of universal use have weights that are constant on the attainable support, so by Proposition~\ref{prop:endpoints} an optimal design for these targets with equal costs is supported on the control and coupon arms, although not necessarily with the allocation of the original experiment, and in the equal-cost design comparison observing treatment status reduces the design criterion by between 25 and 33 percent.

The last question is how much a researcher gains by spending part of the sample to learn the propensities before choosing the estimator, as in the robust procedure of Section~\ref{sec:inference}. In these experiments the prices and the coupons have already been assigned, so splitting the sample cannot change the arms or the allocation, and the exercise only measures what learning the propensities is worth for choosing the coefficients under the design that was run. I split the compounds in Ghana and the units of inference in Malawi at random into a pilot with 20 or 40 percent of them and a main sample with the rest, build simultaneous Hoeffding bands for the propensities from the cluster means of the pilot with $\gamma=0.01$, make them monotone, and choose the coefficients against the bands on the main sample, with a variance bound that allows any dependence within a cluster. In the bidding group the pilot also reveals each bid, and if nobody buys above the bid and refusals below it are bounded, the share of bids at or above a price bounds the take-up at every price from the same pilot households. Among the 164 households whose bid was at least the price drawn, 162 bought the filter and none of the others did, and I lower the band from the bids by $\eta=0.05$ at every price, a sensitivity bound that the observed refusal rate of 0.012 motivates but does not establish, with $\eta=0$ as the case of perfect compliance with the mechanism. Table~\ref{tab:ghana} reports the median length over 51 random splits. For the average treatment effect the pilot over prices makes the interval longer, because with bands of this width the propensities of the extreme arms may coincide, so that the bias bound often remains at one half while the main sample becomes smaller, and the pilot with the bids shortens the interval of \citet{armstrong2018optimal} to 0.94 but the finite-sample interval only from 1.20 to 1.19. For $w(u)=u$ the bids shorten the interval from 0.81 to between 0.63 and 0.65, and the finite-sample interval from 0.84 to 0.72, about 14 percent, and allowing for refusals with $\eta=0.05$ adds about 0.01. In Malawi the pilot shortens the interval for $w(u)=u$ in Mwanza from 0.79 to 0.77 and 0.75, and it does not help in Neno, where the units of inference are few and large. These splits measure the value of learning the propensities to choose the coefficients with the arms that exist, and not the value of using the pilot to choose the support or the allocation. Wherever I report an interval based on the estimated bounds in Figure~\ref{fig:expost}, it is shorter than the corresponding interval obtained by splitting the sample. The simulations of Section~\ref{sec:inference} and the counterfactual designs above show the value of learning the participation curve before choosing the experiment, and once the experiment has been conducted, the treatment decisions and the outcomes can be used together without a separate pilot.

\begin{table}[H]
\centering
\caption{Interval lengths under alternative information about the propensities}\label{tab:ghana}
\begin{tabular}{llcccccc}
\hline
 & & Calibrated & No & \multicolumn{2}{c}{Pilot by arm} & \multicolumn{2}{c}{Pilot with bids} \\
Design & Target & propensities & pilot & 20\% & 40\% & 20\% & 40\% \\
\hline
\multicolumn{8}{l}{\textit{Interval of Armstrong and Kolesár}} \\
Three prices & ATE & 0.54 & 1.13 & 1.15 & 1.17 & & \\
Three prices & $w(u)=u$ & 0.41 & 0.81 & 0.76 & 0.73 & & \\
Seventeen prices & ATE & 0.37 & 1.12 & 1.15 & 1.17 & 1.08 & 0.94 \\
Seventeen prices & $w(u)=u$ & 0.35 & 0.81 & 0.82 & 0.78 & 0.65 & 0.63 \\
Mwanza & ATE & 0.82 & 1.08 & 1.10 & 1.12 & & \\
Mwanza & $w(u)=u$ & 0.64 & 0.79 & 0.77 & 0.75 & & \\
Neno & ATE & 0.98 & 1.16 & 1.19 & 1.22 & & \\
Neno & $w(u)=u$ & 0.68 & 0.81 & 0.81 & 0.80 & & \\
\multicolumn{8}{l}{\textit{Finite-sample interval}} \\
Three prices & ATE & 0.75 & 1.21 & 1.24 & 1.28 & & \\
Three prices & $w(u)=u$ & 0.53 & 0.84 & 0.83 & 0.81 & & \\
Seventeen prices & ATE & 0.53 & 1.20 & 1.23 & 1.27 & 1.23 & 1.19 \\
Seventeen prices & $w(u)=u$ & 0.50 & 0.84 & 0.85 & 0.85 & 0.72 & 0.72 \\
Mwanza & ATE & 0.92 & 1.14 & 1.16 & 1.18 & & \\
Mwanza & $w(u)=u$ & 0.68 & 0.81 & 0.78 & 0.78 & & \\
Neno & ATE & 1.23 & 1.27 & 1.31 & 1.35 & & \\
Neno & $w(u)=u$ & 0.72 & 0.83 & 0.83 & 0.82 & & \\
\hline
\end{tabular}
\begin{minipage}{0.95\textwidth}
\vspace{0.5em}
\footnotesize Notes. In Ghana, households with children aged five or younger at the one-month follow-up, 418 in 244 compounds in the three-price group and 368 in 229 compounds in the bidding group. In Malawi, the two follow-ups pooled, with households as units of inference in Mwanza and coverage areas of community health workers in Neno. Each entry is the length of the interval intersected with the range of the parameter, using a variance bound that allows any dependence within a unit of inference. The known-propensity calibration treats the isotonic propensities estimated on the whole sample as known, only to measure the cost of learning them, and is not a valid interval. The pilot columns split the units of inference at random, use Hoeffding bands for cluster means with $\gamma=0.01$ and choose the coefficients against the band on the remaining units, and the bids assume $\eta=0$. Pilot entries are medians over 51 random splits with a fixed seed. Excluding the calibration, the median relative influence of a unit of inference, $\Delta_{\mathrm{cl}}$ in Section~\ref{sec:inference}, ranges from 0.43 to 0.71 across the Ghana cells and from 0.11 to 0.42 in Malawi. In simulations on the compounds of the Ghana samples, which vary the dependence of treatment decisions and potential outcomes within compounds, the take-up curve within the bands and the response functions that determine the bias, the lowest estimated coverage of the interval of Armstrong and Kolesár among the configurations simulated again with 100{,}000 samples is 0.950 at the nominal level of 0.95 without a pilot and 0.960 with a pilot, where the main sample uses the nominal level of 0.96 given the band, and Appendix~\ref{app:numerical} describes these simulations. They do not establish uniform coverage in finite samples, which the finite-sample intervals guarantee under the maintained assumptions.
\end{minipage}
\end{table}

\section{Conclusion}\label{sec:conclusion}

When an experiment randomizes an incentive and people decide whether to take the treatment, the incentives that the researcher offers decide which part of the population the experiment can see. If the policy of interest reaches people whom no incentive moves, part of its effect stays unknown with any sample size, and the researcher has to decide how much of the budget to spend on seeing more of the population and how much on estimating precisely what can be seen. In this paper I treat this choice as a design problem and solve it together with the choice of the estimator. The width of what the experiment cannot identify becomes an approximation error that depends on where the incentives are placed, and adding the sampling error gives the length of the confidence interval as a simple function of the incentives, the number of participants at each one and the estimator.

Several of the best designs differ from the ones used in practice, since equally spaced take-up rates can leave more uncertainty than take-up rates placed where the policy gives more weight, and an experiment that randomizes between the two policies that define the parameter can be worse than one that accepts some bias in exchange for precision. For the average treatment effect and other parameters that treat everybody in the attainable range in the same way, an optimal design with equal or concave costs uses only the lowest and the highest incentives, while for parameters that give more weight to people who are hard to persuade the design spreads the participants over many incentives. Costs also change the design, because an arm in which everybody takes a free product is expensive, and with a small budget it is better to leave it out. For experiments that fix their incentives in advance there is also a limit that no design can beat when the budget is large. The shortest interval has a part that comes from what the best incentives still leave unidentified and a part that comes from sampling, and the second part falls in proportion to one over the square root of the budget, so that the researcher knows in advance how much a larger budget can buy.

Learning the take-up rates before the experiment is worth less than one might expect when the pilot only records decisions at a few prices, because a design that does not need these rates is already hard to improve on. It is worth much more when the pilot asks each participant how much they would pay and the bids reveal the threshold that governs the purchase, because then each observation gives a point of the take-up curve at every price. In the water-filter experiment in Ghana, the same budget spent on the optimal design gives a worst-case interval about half as long as the one of the three posted prices for the parameter that weights hard-to-persuade households, and much shorter still for the average treatment effect, while in the chlorine experiment in Malawi the best design keeps the control and coupon arms and gains most from recording who uses chlorine. For a researcher planning an encouragement experiment, the practical message is to decide the incentives with the policy question in mind, to record who takes the treatment and not only the outcome, and, when take-up is uncertain and the mechanism allows it, to learn it from bids, which say much more about the take-up curve than decisions at a few posted prices.

\bibliographystyle{chicago}
\bibliography{refs}

\clearpage
\appendix
\counterwithin{equation}{section}
\renewcommand{\theequation}{\thesection\arabic{equation}}
\section{Proofs}\label{app:proofs}

\paragraph{Proof of Proposition~\ref{prop:width}.} In the full model the problem in \eqref{eq:width} is a linear program with a finite number of equality constraints. Attaching a multiplier $a_k$ to the restriction $\int_0^{p_k}h_1=0$ and a multiplier $b_k$ to $\int_{p_k}^1h_0=0$, the Lagrangian is
\[
\int_0^1\Big\{w-\sum_k a_k\mathbf{1}\{u<p_k\}\Big\}h_1\,du-\int_0^1\Big\{w+\sum_k b_k\mathbf{1}\{u>p_k\}\Big\}h_0\,du ,
\]
and its supremum over functions with $|h_d|\le 1$ is $\int_0^1|w-f|\,du+\int_0^1|w-h|\,du$, with $f=\sum_k a_k\mathbf{1}\{u<p_k\}$ and $h=-\sum_k b_k\mathbf{1}\{u>p_k\}$. Minimizing over the multipliers gives the dual problem, and the two values coincide by the duality between a quotient space and an annihilator. Let $X=L_1\oplus L_1$ with the norm $\|(g_1,g_0)\|=\|g_1\|_1+\|g_0\|_1$, so that its dual is $L_\infty\oplus L_\infty$ with the norm $\max(\|h_1\|_\infty,\|h_0\|_\infty)$, let $v=(w,-w)\in X$, which requires $w\in L_1$, and let $S\subset X$ be the span of the moment weights $(\mathbf{1}\{u<p_k\},0)$ and $(0,\mathbf{1}\{u>p_k\})$. The feasible set in \eqref{eq:width} is the unit ball of the annihilator $S^\perp$, and since $S$ is finite dimensional it is closed, so that $\sup\{\langle v,h\rangle:h\in S^\perp,\|h\|\le1\}=\operatorname{dist}(v,S)$, and the distance is attained. This distance is the minimum in the proposition. In the mean-only model there is one restriction per arm, $\int_0^{p_k}h_1+\int_{p_k}^1h_0=0$, so that a single multiplier $\gamma_k$ multiplies both terms, which is the same as imposing $a_k=b_k=\gamma_k$ in the expression above. In the full model the two minimizations separate, and within each cell where $f$ or $h$ is free the minimum of $\int|w-c|$ over constants $c$ is attained at the median of $w$ in the cell. $\square$

\paragraph{Proof of Corollary~\ref{cor:jarms}.} For $w(u)=u$, the minimum of $\int|u-c|\,du$ over a cell of length $\ell$ is $\ell^2/4$. By Proposition~\ref{prop:width}, the cells $[0,p_1]$ and $(p_1,p_2),\dots,(p_{J-1},p_J)$ of the treated side contribute $p_1^2/4$ and $\Delta_j^2/4$, with $\Delta_j=p_{j+1}-p_j$, the region above $p_J$ contributes $\int_{p_J}^1u\,du=(1-p_J^2)/2$, the cells of the untreated side contribute $\Delta_j^2/4$ and $(1-p_J)^2/4$, and the region below $p_1$ contributes $p_1^2/2$. Therefore
\[
W(\mathcal{P})=\tfrac34p_1^2+\tfrac12\sum_{j=1}^{J-1}\Delta_j^2+\tfrac14(1-p_J)^2+\tfrac12(1-p_J^2).
\]
The derivative with respect to $p_J$ is $-p_{J-1}-(1-p_J)/2\le 0$, so that $p_J=1$ is optimal. Given $p_1=a$ and $p_J=1$, the sum of squared gaps with total length $1-a$ is minimized by equal gaps, which gives $\tfrac34a^2+(1-a)^2/\{2(J-1)\}$. This function is convex in $a$, and its first-order condition gives $a=2/(3J-1)$, so that $p_j=a+(j-1)(1-a)/(J-1)=(3j-1)/(3J-1)$, and substituting these values gives the width $3/\{2(3J-1)\}$. $\square$

\paragraph{A primal-dual certification lemma.} The criterion \eqref{eq:criterion} with candidate propensities $\{p_k\}$ and costs $\{c_k\}$ is $\int|w-f|+\int|w-h|+\tau\sum_k\sqrt{c_k}\,\{p_ka_k^2+(1-p_k)b_k^2\}^{1/2}$. Writing $\int|w-f|=\sup\int\varphi_f(w-f)$ and $\int|w-h|=\sup\int\varphi_h(w-h)$ over functions with values in $[-1,1]$, and $\{pa^2+(1-p)b^2\}^{1/2}=\sup\{xa+yb:\,x^2/p+y^2/(1-p)\le 1\}$, and defining $F(p)=\int_0^p\varphi_f$ and $G(p)=\int_p^1\varphi_h$, the criterion becomes
\[
\sup\Big\{\int_0^1 w\,(\varphi_f+\varphi_h)\,du-\sum_k a_k\{F(p_k)-\tau\sqrt{c_k}\,x_k\}+\sum_k b_k\{G(p_k)+\tau\sqrt{c_k}\,y_k\}\Big\}.
\]
Minimizing over unrestricted coefficients, any feasible choice of the dual variables gives a lower bound on the length when $F(p_k)=\tau\sqrt{c_k}\,x_k$ and $G(p_k)=-\tau\sqrt{c_k}\,y_k$ for every candidate propensity. The dual problem in the full model is therefore to maximize $\int_0^1w\,(F'-G')\,du$ over functions $F$ and $G$ with $F(0)=0$, $G(1)=0$, slopes in $[-1,1]$, and
\begin{equation}\label{eq:ellipse}
\frac{F(p)^2}{p}+\frac{G(p)^2}{1-p}\le\tau^2c(p)
\end{equation}
at every attainable propensity in $(0,1)$. At the ends of the support the norm $\{pa^2+(1-p)b^2\}^{1/2}$ is only a seminorm, and the constraint becomes $|G(0)|\le\tau\sqrt{c(0)}$ at $p=0$ and $|F(1)|\le\tau\sqrt{c(1)}$ at $p=1$. In the mean-only model the coefficients satisfy $a_k=b_k$, the statistical term of an arm is $\tau\sqrt{c_k}\,|a_k|$, and the constraint becomes $|F(p)-G(p)|\le\tau\sqrt{c(p)}$. I do not need strong duality for the results below. Any feasible dual pair gives a lower bound on the length of every design, so that a design whose length equals the value of a feasible dual pair is optimal. This happens when $\varphi_f$ equals the sign of $w-f$ wherever $w\ne f$, $\varphi_h$ equals the sign of $w-h$ wherever $w\ne h$, constraint \eqref{eq:ellipse} holds with equality wherever the coefficients are different from zero, and the coefficients are aligned with the dual pair, $(a(p),-b(p))=\lambda(p)\,(F(p)/p,\,G(p)/(1-p))$ for some $\lambda(p)\ge0$, where at $p=1$ only the first component is required and at $p=0$ only the second.

\paragraph{Proof of Proposition~\ref{prop:equalcost}.} Let $c=1$, $q=1-\tau$ and $A=q/(1+\tau)$, and consider $F(p)=-\tau p$ and $G(p)=\tau(1-p)$ for $p\le A$, and $F(p)=p-q$ and $G(p)=(1-p)(1-q^2/p)^{1/2}$ for $p>A$. For $p\le A$, constraint \eqref{eq:ellipse} holds with equality because $\tau^2p+\tau^2(1-p)=\tau^2$. For $p>A$,
\[
\frac{(p-q)^2}{p}+(1-p)\Big(1-\frac{q^2}{p}\Big)=p-2q+\frac{q^2}{p}+1-p-\frac{q^2}{p}+q^2=(1-q)^2=\tau^2 ,
\]
so that it also holds with equality. Both functions are continuous at $A$, because $A-q=-\tau A$ and $1-q^2/A=1-q(1+\tau)=\tau^2$, and $F(0)=0$, $G(1)=0$ and $F(1)=\tau$, while the slope of $F$ is $-\tau$ or one. For $p>A$, writing $s(p)=(1-q^2/p)^{1/2}$, the slope of $G$ is $-s(p)+(1-p)q^2/\{2p^2s(p)\}$, which is larger than $-1$ because $s(p)<1$. Its second term decreases in $p$ while $s(p)$ increases, so that the slope decreases in $p$, and at $p=A$ it is $-\tau+(1-A)(1+\tau)^2/(2\tau)=-\tau+(1+\tau)=1$, using $1-A=2\tau/(1+\tau)$ and $q/A=1+\tau$. Therefore the slopes of $G$ are in $[-1,1]$ and the dual pair is feasible. On the primal side, the proposed design has $h(u)=u$, so that $w-h=0$ and the sign condition for $\varphi_h$ holds trivially, and it has $f(u)=u$ on $[0,A]$ and $f(u)<u$ on $(A,1]$, because $f'(u)<1$ for $u>A$. When $u\ge q$ this is immediate since $f'(u)\le0$, and when $A<u<q$ it is equivalent to $(q-u)^2<u(u-q^2)$, that is, to $q(1+u)<2u$, or $u>q/(2-q)=A$. Therefore $\varphi_f=F'=1$ is the sign of $w-f$ on $(A,1]$. The alignment condition holds for $p\le A$, where $a=b=-1$, $F(p)/p=-\tau$ and $G(p)/(1-p)=\tau$, so that $\lambda=1/\tau$, and for $p>A$, where $a(p)=-f'(p)$, $b(p)=-1$, $F(p)/p=(p-q)/p$ and $G(p)/(1-p)=s(p)$, so that $\lambda=1/s(p)$ and
\[
\lambda(p)\frac{F(p)}{p}=\frac{p-q}{\{p(p-q^2)\}^{1/2}}=-f'(p).
\]
Finally, the atom $f(1)$ at $p=1$ is aligned with $F(1)=\tau>0$ when $f(1)>0$. To see that this holds for $0<\tau\le1/3$, note that $f'\ge0$ on $(A,q]$, so that $f(q)\ge f(A)=A$, and that on $[q,1]$ we have $u-q\le\tau$ and $u(u-q^2)\ge q^2\tau$, so that $-f'(u)\le\sqrt\tau/q$. Therefore $f(1)\ge A-\tau^{3/2}/q$, and with $\tau\le1/3$ we have $A\ge1/2$ and $\tau^{3/2}/q\le1/(2\sqrt3)$, so that $f(1)>0$. The design and the dual pair therefore satisfy all the conditions of the previous paragraph, and the design is optimal. $\square$

\paragraph{Proof of Proposition~\ref{prop:direct}.} With equal costs, the direct estimator has $a=b=1$ at $r$ and $a=b=-1$ at $l$, so that $f=h=w$ and the length is $\tau\{1+1\}=2\tau$. Multiplying the treated coefficients by $1-\varepsilon$ gives $f=(1-\varepsilon)w$ and $h=w$, so that the bias term is $\varepsilon(r-l)$ and the statistical term is $\tau[\{l(1-\varepsilon)^2+1-l\}^{1/2}+\{r(1-\varepsilon)^2+1-r\}^{1/2}]$. The derivative of the length at $\varepsilon=0$ is $(r-l)-\tau(l+r)$, which is negative under the first condition. Multiplying the untreated coefficients by $1-\varepsilon$ instead gives the derivative $(r-l)-\tau\{(1-l)+(1-r)\}$, which is negative under the second condition. $\square$

\paragraph{Proof of the condition for dropping the atom.} An atom with coefficients $(a_1,b_1)$ at $p=1$ contributes $\tau\sqrt{c(1)}\,|a_1|$ to the statistical term, because $b_1$ multiplies $1-p=0$. Setting $a_1=b_1=0$ changes $f$ by $a_1$ on $[0,1)$ and leaves $h$ unchanged, so that the bias term increases by at most $|a_1|$. If $\tau\sqrt{c(1)}>1$, the change reduces the length by at least $(\tau\sqrt{c(1)}-1)|a_1|$, which is positive when $a_1\ne0$, so that every optimal design has $a_1=0$, and the change preserves the restriction $a=b$ of the mean-only model. $\square$

\paragraph{Proof of Proposition~\ref{prop:endpoints}.} Take a design with coefficients $(a_k,b_k)$ at propensities $p_k\in[l,r]$, and let $\lambda_k=(r-p_k)/(r-l)$. Replace each arm by two arms, one at $l$ with coefficients $\lambda_k(a_k,b_k)$ and one at $r$ with coefficients $(1-\lambda_k)(a_k,b_k)$. For $u<l$ the new approximating functions are $\sum_k a_k$ and $0$, as before, and for $u>r$ they are $0$ and $-\sum_k b_k$, as before, so that the approximation error outside $(l,r)$ does not change. For $u\in(l,r)$ the new function $\tilde f$ is constant and equal to $\sum_k(1-\lambda_k)a_k=\sum_ka_k(p_k-l)/(r-l)$, which is the average of $f$ over $(l,r)$, and the same holds for $\tilde h$. Since $w$ is equal to a constant $w_0$ on $(l,r)$, Jensen's inequality gives $\int_l^r|w_0-\tilde f|\le\int_l^r|w_0-f|$, and similarly for $h$, so that the bias term does not increase. For the statistical term, let $Q(p;a,b)=\{c(p)\,(pa^2+(1-p)b^2)\}^{1/2}$. For fixed coefficients, $Q$ is the geometric mean of two nonnegative concave functions of $p$, so that it is concave in $p$, and since $p_k=\lambda_kl+(1-\lambda_k)r$,
\[
Q(l;\lambda_ka_k,\lambda_kb_k)+Q(r;(1-\lambda_k)a_k,(1-\lambda_k)b_k)=\lambda_kQ(l;a_k,b_k)+(1-\lambda_k)Q(r;a_k,b_k)\le Q(p_k;a_k,b_k),
\]
using that $Q$ is homogeneous of degree one in the coefficients. Merging all the arms at $l$ into one arm, and all the arms at $r$ into one arm, does not increase the statistical term because $Q(l;\cdot)$ and $Q(r;\cdot)$ satisfy the triangle inequality. They are norms when the endpoint is interior and seminorms when $l=0$ or $r=1$, and the inequality holds in both cases. The transformation preserves $a_k=b_k$, so the argument also applies to the mean-only model. The problem restricted to the two endpoints is finite dimensional. After setting to zero the coefficients that affect neither the bias nor the variance, such as $a$ at $p=0$ and $b$ at $p=1$, the criterion is coercive in the remaining coefficients when $\tau>0$, so that it has a minimizer, which is therefore optimal among all designs on $[l,r]$. The same transformation applies to designs given by coefficient measures, by integrating the shares $(r-p)/(r-l)$ and $(p-l)/(r-l)$ against them. When $w$ is constant between consecutive points $t_0<t_1<\dots<t_J$ of the attainable support, each of which is attainable, applying the same transformation on each interval $[t_{j-1},t_j]$ shows that there is an optimal design supported on $\{t_0,\dots,t_J\}$. $\square$

\paragraph{Proof of Proposition~\ref{prop:gap}.} I use the certification lemma with the dual pair $F(p)=-\tau p$ for $p\le A$ and $F(p)=p-q$ for $p>A$, and
\[
G(p)=\begin{cases}\tau(1-p) & p\le A,\\ J(p) & A<p\le T,\\ g+H-p & T<p\le H,\\ 1+p-2k & H<p\le k,\\ 1-p & p>k.\end{cases}
\]
The function $G$ is continuous, because $J(A)=\tau(1-A)$ by $A-q=-\tau A$, both linear pieces equal $g$ at $H$ and $1-k$ at $k$, and $J(T)=g+H-T$. The last equality follows from the definition of $T$. Let $E(p)=(p-q)^2/p+(R-p)^2/(1-p)$. Then $E(H)=\tau^2$ because $g=J(H)$, and multiplying $E(p)=\tau^2$ by $p(1-p)$ gives a quadratic equation whose roots have product $q^2/(\tau^2+1+2q-2R)$, so that $T$ is its other root, $E(T)=\tau^2$, and $J(T)^2=(R-T)^2$. Feasibility of the dual pair follows piece by piece. The slopes of $F$ are $-\tau$ and one, the slopes of $G$ are $-\tau$, $J'$, $-1$, one and $-1$, and $J'$ lies in $[-1,1]$ on $[A,T]$ because $J$ is concave, being the upper boundary of the set $\{(p,y):(p-q)^2/p+y^2/(1-p)\le\tau^2\}$, which is convex as a sublevel set of a sum of two quadratic-over-linear functions, with $J'(A)=1$ and $J'(T)\ge-1$. The cone constraint holds with equality on $[0,T]$ by construction and at $H$ because $E(H)=\tau^2$, and on $(T,H)$ it reads $E(p)\le\tau^2$, which holds strictly because $E''(p)=2q^2/p^3+2(R-1)^2/(1-p)^3>0$ and $E$ equals $\tau^2$ at both ends. At $p=0$ it reads $|G(0)|=\tau\le\tau$. On the primal side, $f(u)=u$ on $[0,A]$, $f(u)=A+\int_A^uv$ on $(A,T]$, $f=f_T$ on $(T,H]$ and $f=0$ above $H$, while $h(u)=u$ on $[0,T]$, $h=T$ on $(T,H]$ and $h=k$ above $H$. Since $v(A)=1$ and $v<1$ on $(A,T]$, $f<u$ on $(A,1]$, which matches $F'=1$ there. The sign condition for $h$ requires $-G'$ to be the sign of $u-h$, which holds because $h=T<u$ on $(T,H]$, $h=k>u$ on $(H,k]$ and $h=k<u$ above $k$. Alignment holds with $\lambda=1/\tau$ on $(0,A)$, as in the proof of Proposition~\ref{prop:equalcost}, and with $\lambda(p)=(1-p)/J(p)$ on $(A,T)$, where $\lambda(p)\,(p-q)/p=-v(p)$ and $\lambda(p)J(p)/(1-p)=1$. At $H$, the atom $(f_T,k-T)$ must be a nonnegative multiple of $((H-q)/H,\,g/(1-H))$, which, since $f_T$, $k-T$, $H-q$ and $g$ are positive, is the scalar equation in the proposition. The design is therefore optimal. Finally, for any optimal design the value equals the value of this dual pair, so that every inequality in the weak duality argument holds with equality, and in particular the cone constraint must hold with equality wherever the design has coefficients. Since it is strict on $(T,H)$, no optimal design has coefficients there. $\square$

\paragraph{Proof of Proposition~\ref{prop:coverage}.} The coefficients are fixed before the outcome sample is drawn, and with a pilot the argument holds conditionally on it. If $\bar\sigma_B=0$ the estimator is deterministic given the design and the interval $\hat\theta_B\pm\bar b_B$ always covers, so suppose $\bar\sigma_B>0$. Write $\hat\theta_B-\theta=\{E_P\hat\theta_B-\theta\}+S_B$, where $S_B=\sum_i\xi_{Bi}$ is a sum of independent terms with mean zero. The first term is bounded in absolute value by $\bar b_B$, so that the interval fails to cover only if $|S_B|>z\bar\sigma_B$, with $z=z_{1-\alpha/2}$. Each term satisfies $|\xi_{Bi}|\le r_k/n_k\le\Delta_B\bar\sigma_B$, and the variance $\sigma_B^2(P)$ of $S_B$ is at most $\bar\sigma_B^2$. Fix $\eta_B=\Delta_B^{1/3}$. If $\sigma_B(P)\le\eta_B\bar\sigma_B$, Chebyshev's inequality gives $\Pr_P(|S_B|>z\bar\sigma_B)\le\eta_B^2/z^2$. Otherwise, since $\sum_iE_P|\xi_{Bi}|^3\le\Delta_B\bar\sigma_B\,\sigma_B^2(P)$, the Berry--Esseen inequality for independent, non-identically distributed terms bounds the distance between the distribution of $S_B/\sigma_B(P)$ and the standard normal by $C\Delta_B\bar\sigma_B/\sigma_B(P)\le C\Delta_B/\eta_B$, for a universal constant $C$. Since $z\bar\sigma_B/\sigma_B(P)\ge z$, this gives $\Pr_P(|S_B|>z\bar\sigma_B)\le\alpha+2C\Delta_B^{2/3}$. In both cases the bound does not depend on $P$ and converges to $\alpha$ when $\Delta_B\to 0$. When the units of inference are independent and the observations within a unit may be dependent, the same argument applies to the unit terms $\xi_{Bg}=\sum_{i\in g}\xi_{Bi}$, which are independent with mean zero, satisfy $|\xi_{Bg}|\le R_g\le\Delta_{\mathrm{cl}}\bar\sigma_{\mathrm{cl}}$ and have standard deviation at most $q_g$ by Minkowski's inequality, so that the variance of $S_B$ is at most $\bar\sigma_{\mathrm{cl}}^2$ and the bound holds with $\bar\sigma_{\mathrm{cl}}$ and $\Delta_{\mathrm{cl}}$ in place of $\bar\sigma_B$ and $\Delta_B$. The proof of Lemma~\ref{lem:akcoverage} and the concentration bounds for the finite-sample interval change in the same way, using the unit ranges $R_g$. $\square$

\paragraph{Finite-sample interval.} An observation in arm $k$ contributes $\{a_kD(Y-\tfrac12)+b_k(1-D)(Y-\tfrac12)\}/n_k$, which takes values in an interval of length $r_k/n_k$, where in $r_k=\max(|a_k|,|b_k|)$ a coefficient that multiplies an event of probability zero, such as $b_k$ when $p_k=1$, is left out. Hoeffding's inequality gives $\Pr_P(|S_B|>t)\le 2\exp\{-2t^2/\sum_kr_k^2/n_k\}$, and setting the right side equal to $\alpha$ gives the radius $(\tfrac12\log(2/\alpha)\sum_kr_k^2/n_k)^{1/2}$, to which the worst-case bias is added. $\square$

\paragraph{Estimated bounds after the experiment.} Order the arms so that $p_1\le\dots\le p_K$, set $p_0=0$, $p_{K+1}=1$, $T_0=0$ and $C_{K+1}=0$, where $T_k=E_k[DY]=\int_0^{p_k}m_1$ and $C_k=E_k[(1-D)Y]=\int_{p_k}^1m_0$, and let $\mu_k=T_k-T_{k-1}$ and $\nu_k=C_k-C_{k+1}$ be the masses of $m_1$ on $[p_{k-1},p_k]$ and of $m_0$ on $[p_k,p_{k+1}]$. In the full model these masses are the only restrictions on the response functions, cell by cell, and $m_1$ is free on $[p_K,1]$ and $m_0$ on $[0,p_1]$. On a cell $[a,b]$ with mass $\mu$, a function with values in $[0,1]$ minimizes $\int_a^bu\,m(u)\,du$ by putting the mass at the bottom of the cell and maximizes it by putting the mass at the top, with values $a\mu+\mu^2/2$ and $b\mu-\mu^2/2$. Applying this to both response functions gives, for $w(u)=u$,
\begin{align*}
L&=\sum_{k=1}^K\bigl(p_{k-1}\mu_k+\tfrac12\mu_k^2-p_{k+1}\nu_k+\tfrac12\nu_k^2\bigr)-\tfrac12p_1^2,\\
U&=\sum_{k=1}^K\bigl(p_k\mu_k-\tfrac12\mu_k^2-p_k\nu_k-\tfrac12\nu_k^2\bigr)+\tfrac12(1-p_K^2),
\end{align*}
and for the average treatment effect $L=T_K-C_1-p_1$ and $U=T_K-C_1+1-p_K$. Both are polynomials in the arm means and remain smooth when two propensities coincide, in which case the corresponding mass is zero in the population. The width for $w(u)=u$ is $U-L=\{p_1^2+1-p_K^2\}/2+\sum_k\mu_k(d^1_k-\mu_k)+\sum_k\nu_k(d^0_k-\nu_k)$ with $d^1_k=p_k-p_{k-1}$ and $d^0_k=p_{k+1}-p_k$, and since $\mu(d-\mu)=d^2/4-(\mu-d/2)^2$, its largest value over the response functions is attained when every mass is half of its cell, and it exceeds the width at given masses by $\sum_k(\mu_k-d^1_k/2)^2+\sum_k(\nu_k-d^0_k/2)^2$. For the average treatment effect the width $p_1+1-p_K$ does not depend on the masses.

\section{First-order optimal length with restricted support}\label{app:minimax}
\setcounter{theorem}{0}\setcounter{lemma}{0}\setcounter{corollary}{0}
\renewcommand{\thetheorem}{B.\arabic{theorem}}\renewcommand{\thelemma}{B.\arabic{lemma}}\renewcommand{\thecorollary}{B.\arabic{corollary}}
\renewcommand{\theHtheorem}{B.\arabic{theorem}}\renewcommand{\theHlemma}{B.\arabic{lemma}}\renewcommand{\theHcorollary}{B.\arabic{corollary}}

This appendix proves Theorem~\ref{thm:frontier}. For a class of targets that includes the average treatment effect, the effect on individuals who never take the treatment, the effect on individuals who always take it and the running example $w(u)=u$ under restricted support, a design built from the arms of Section~\ref{sec:results} together with the interval of \citet{armstrong2020simple} attains the smallest first-order length of any uniformly honest confidence interval whose length is bounded with high probability, for any nonadaptive design that satisfies the budget. The upper bound uses the critical value of \citet{armstrong2020simple}, and the lower bound uses a least favorable one-dimensional subfamily of data-generating processes, in the tradition of \citet{donoho1994statistical}, together with a bound on the statistical information that a single observation can provide per unit of budget. That bound is what connects the design problem to the inference problem, because it holds for every attainable propensity and not only for the arms of the optimal design.

\paragraph{Setting.} The attainable propensities form the interval $[l,r]$ with $0\le l<r\le 1$, and the cost $c$ is concave on $[l,r]$ with $0<\underline c\le c\le\overline c<\infty$. The model is the full model of Section~\ref{sec:identification} with known propensities, and $\mathcal M$ denotes the class of data-generating processes that satisfy its assumptions. A design is a finite set of propensities $p_k\in[l,r]$ with sample sizes $n_k$ that satisfy $\sum_kn_kc(p_k)\le B$ and that are fixed before any experimental data, including treatment status, are observed, and the number of arms may grow with the budget. A design that chooses later arms after observing the treatment or the outcome of earlier participants is adaptive and is not covered by the results below, except for the independent pilot that records only treatment decisions, which I treat after the proof. The data are independent draws of $(D,Y)$ in each arm. A confidence procedure is a sequence of random intervals $CI_B$, and it is uniformly asymptotically honest when
\begin{equation}\label{eq:honest}
\liminf_{B\to\infty}\ \inf_{P\in\mathcal M}\ \Pr\nolimits_P\{\theta(P)\in CI_B\}\ge 1-\alpha .
\end{equation}
I measure its length by a deterministic sequence $L_B$ that bounds the length of $CI_B$ except on an event whose probability vanishes uniformly, in the sense that $\sup_{P\in\mathcal M}\Pr_P\{|CI_B|>L_B\}\to 0$. Intervals of fixed length are the special case in which this probability is zero.

The first class of targets has a step weight. Fix breakpoints $l=t_1<t_2<\dots<t_J=r$, and let $w$ be equal to a constant $w_0$ on $[0,t_1]$, to a constant $w_j$ on $(t_j,t_{j+1})$ for $j=1,\dots,J-1$, and to a constant $w_J$ on $(t_J,1]$. The weight, the breakpoints, the support and the cost do not change with the budget. The average treatment effect is the case $J=2$ with $w_0=w_1=w_2=1$, the effect on individuals who never take the treatment is the case $w_0=w_1=0$ and $w_2=1/(1-r)$, which requires $r<1$, and the effect on individuals who always take it is the case $w_0=1/l$ and $w_1=w_2=0$, which requires $l>0$. Let $a^0_j=w_{j-1}-w_j$ for $j<J$ and $a^0_J=w_{J-1}$, and let $b^0_1=-w_1$ and $b^0_j=w_{j-1}-w_j$ for $1<j\le J$. The approximating functions of Section~\ref{sec:design} with coefficients $(a^0,b^0)$ at the breakpoints telescope to $f=w$ almost everywhere on $[0,r)$ and $h=w$ almost everywhere on $(l,1]$, so that the bias of the corresponding estimator comes only from the two regions that no attainable arm reaches, the treated response above $r$ and the untreated response below $l$. Its worst-case bias is $W_w/2$, where
\[
W_w=l\,|w_0|+(1-r)\,|w_J|
\]
is the worst-case width of the identified set when the breakpoints are observed, which is the smallest width that any design can attain. The estimator is unbiased for the center of the identified set, which is the affine functional of the moments
\begin{equation}\label{eq:center}
\theta_c=\sum_{j=1}^J\Big[a^0_j\Big\{T(t_j)-\frac{t_j}{2}\Big\}+b^0_j\Big\{C(t_j)-\frac{1-t_j}{2}\Big\}\Big].
\end{equation}
I restrict attention to $W_w>0$, because for point-identified targets the first-order critical value and the lower-bound argument are different. Finally, let
\[
Q_j=\{t_j(a^0_j)^2+(1-t_j)(b^0_j)^2\}^{1/2},\qquad M_w=\sum_{j=1}^J\sqrt{c(t_j)}\,Q_j .
\]
For the average treatment effect, $M_w=\sqrt{r\,c(r)}+\sqrt{(1-l)\,c(l)}$. The constant $M_w$ is positive whenever $W_w$ is positive. If $M_w$ were zero, every $Q_j$ would be zero, so that $f$ would vanish on $[0,r)$ and $h$ on $(l,1]$, and since $f=w_0$ on $[0,l)$ and $h=w_J$ on $(r,1]$, both $l|w_0|$ and $(1-r)|w_J|$ would be zero.

\begin{theorem}\label{thm:minimax}
Suppose that $0<\alpha<1/2$ and that the step weight, the support and the cost satisfy the conditions above with $W_w>0$. Then the following holds in the full model with known propensities.
\begin{enumerate}
\item[(i)] For any sequence of designs that satisfy the budget and any uniformly asymptotically honest confidence procedure with length bound $L_B$,
\[
\liminf_{B\to\infty}\sqrt B\,(L_B-W_w)\ \ge\ z_{1-\alpha}\,M_w .
\]
\item[(ii)] Let $q_j=Q_j/\{\sqrt{c(t_j)}\,M_w\}$. The design that puts $n_j=\lfloor B\,q_j\rfloor$ observations at every breakpoint with $Q_j>0$, together with the estimator with coefficients $(a^0,b^0)$ and the interval $\hat\theta\pm\bar\sigma_B\,\chi_\alpha(\bar b/\bar\sigma_B)$ with $\bar b=W_w/2$, is uniformly asymptotically honest, and its length is
\[
L_B=W_w+\frac{z_{1-\alpha}M_w}{\sqrt B}+o(B^{-1/2}).
\]
\end{enumerate}
\end{theorem}

The theorem compares the design and the interval at the same time, and part (i) does not restrict the estimator, so that a researcher who uses the whole joint distribution of $(D,Y)$ in every arm, any number of interior arms and any estimator cannot improve the first-order constant. The critical value is $z_{1-\alpha}$ and not $z_{1-\alpha/2}$ because the identified set keeps a positive width. When the target is near one end of the set, the interval can fail to cover it only through the sampling error that pushes the estimate toward the other end, so that one of the two tails becomes negligible. The theorem does not cover intervals of random length evaluated by their expected length, which is the criterion of \citet{pitman2026optimal}, designs that use the outcomes of earlier observations to choose later arms, or propensities estimated from data other than an independent pilot that records only treatment decisions, which I treat after the proof. The proof combines the coverage of the interval of \citet{armstrong2020simple}, a bound on the information of each arm and a local asymptotic normality argument, which I state as three lemmas.

\begin{lemma}\label{lem:akcoverage}
Suppose that $0<\alpha<1/2$ and that the assumptions of Proposition~\ref{prop:coverage} hold. Then the interval $\hat\theta_B\pm\bar\sigma_B\,\chi_\alpha(\bar b_B/\bar\sigma_B)$, defined as $\hat\theta_B\pm\bar b_B$ when $\bar\sigma_B=0$, satisfies \eqref{eq:honest}.
\end{lemma}

\begin{proof}
When $\bar\sigma_B=0$ the estimator is deterministic and the interval covers by the definition of $\bar b_B$. Otherwise write $\hat\theta_B-\theta=\beta+S_B$ as in the proof of Proposition~\ref{prop:coverage}, with $|\beta|\le\bar b_B$ and $\sigma_B(P)\le\bar\sigma_B$, and let $R=\bar\sigma_B\,\chi_\alpha(\bar b_B/\bar\sigma_B)$. For a normal variable with mean $\beta$ and standard deviation $\sigma$, the probability of falling outside $[-R,R]$ is
\[
g(\beta,\sigma)=1-\Phi\Big(\frac{R-\beta}{\sigma}\Big)+\Phi\Big(\frac{-R-\beta}{\sigma}\Big).
\]
Since $\chi_\alpha(s)\ge s+z_{1-\alpha}$ for every $s\ge 0$ and $z_{1-\alpha}>0$, we have $R\ge\bar b_B+z_{1-\alpha}\bar\sigma_B>|\beta|$. The derivative of $g$ with respect to $\sigma$ is $\{(R-\beta)\phi((R-\beta)/\sigma)+(R+\beta)\phi((R+\beta)/\sigma)\}/\sigma^2$, which is positive because $R>|\beta|$, and for $\beta\ge 0$ the derivative with respect to $\beta$ is $\{\phi((R-\beta)/\sigma)-\phi((R+\beta)/\sigma)\}/\sigma\ge 0$, because $|R-\beta|\le R+\beta$. The function $g$ is symmetric in $\beta$, so that its largest value on $\{|\beta|\le\bar b_B,\ \sigma\le\bar\sigma_B\}$ is attained at $|\beta|=\bar b_B$ and $\sigma=\bar\sigma_B$, where it is equal to $\alpha$ by the definition of $\chi_\alpha$. With $\eta_B=\Delta_B^{1/3}$, when $\sigma_B(P)>\eta_B\bar\sigma_B$ the Berry--Esseen bound used in the proof of Proposition~\ref{prop:coverage} gives $\Pr_P(|\beta+S_B|>R)\le g(\beta,\sigma_B(P))+2C\Delta_B^{2/3}\le\alpha+2C\Delta_B^{2/3}$. When $\sigma_B(P)\le\eta_B\bar\sigma_B$, the event requires $|S_B|>R-|\beta|\ge z_{1-\alpha}\bar\sigma_B$, and Chebyshev's inequality bounds its probability by $\eta_B^2/z_{1-\alpha}^2$. Both bounds do not depend on $P$ and converge to $\alpha$ and to zero when $\Delta_B\to 0$.
\end{proof}

The least favorable subfamily moves the observable responses in the direction that is hardest to learn per unit of budget and moves the center of the identified set as much as possible. Let $c_j=c(t_j)$ and, for every breakpoint with $Q_j>0$,
\[
\dot T_j=\frac{\sqrt{c_j}\,t_ja^0_j}{Q_j},\qquad \dot C_j=\frac{\sqrt{c_j}\,(1-t_j)\,b^0_j}{Q_j},
\]
with $\dot T_j=\dot C_j=0$ when $Q_j=0$. Since $a^0_1$ multiplies $t_1=l$ and $b^0_J$ multiplies $1-t_J=1-r$, $\dot T_1=0$ when $l=0$ and $\dot C_J=0$ when $r=1$. Let $\dot T(p)$ and $\dot C(p)$ be the functions that interpolate these values linearly between consecutive breakpoints, extended by $\dot T(p)=p\,\dot T_1/l$ on $[0,l]$ when $l>0$ and by $\dot C(p)=(1-p)\,\dot C_J/(1-r)$ on $[r,1]$ when $r<1$. They are generated by the piecewise constant perturbations
\[
\delta_1(u)=\begin{cases}\dot T_1/l, & 0<u<l,\\[1mm] \dfrac{\dot T_{j+1}-\dot T_j}{t_{j+1}-t_j}, & t_j<u<t_{j+1},\end{cases}\qquad
\delta_0(u)=\begin{cases}\dfrac{\dot C_j-\dot C_{j+1}}{t_{j+1}-t_j}, & t_j<u<t_{j+1},\\[2mm] \dot C_J/(1-r), & r<u<1,\end{cases}
\]
where cells of length zero are omitted, so that $\dot T(p)=\int_0^p\delta_1$ and $\dot C(p)=\int_p^1\delta_0$. Let $K_\delta=\max(\|\delta_1\|_\infty,\|\delta_0\|_\infty)$, which is finite because the breakpoints are fixed, and let $\bar t=1/(2K_\delta)$. For $|t|\le\bar t$, the process $P_t^{\pm}$ has treated response $m_1=\tfrac12+t\,\delta_1$ on $[0,r]$ and untreated response $m_0=\tfrac12+t\,\delta_0$ on $[l,1]$, both with values in $[0,1]$. In the regions that the experiment never observes, $P_t^{+}$ sets the treated response above $r$ equal to $\mathbf 1\{w_J>0\}$ and the untreated response below $l$ equal to $\mathbf 1\{w_0<0\}$, which maximizes the target, and $P_t^{-}$ makes the opposite choices. Potential outcomes are Bernoulli draws with these conditional means given $U$, independent of the incentive, so that both processes belong to $\mathcal M$. In every arm $p\in[l,r]$ the observed moments are $T_t(p)=p/2+t\,\dot T(p)$ and $C_t(p)=(1-p)/2+t\,\dot C(p)$, so that $P_t^+$ and $P_t^-$ generate the same distribution of the data. By \eqref{eq:center} the center moves by $\sum_j(a^0_j\dot T_j+b^0_j\dot C_j)=\sum_j\sqrt{c_j}\,Q_j$ per unit of $t$, and therefore
\begin{equation}\label{eq:lfvalues}
\theta(P_t^{\pm})=t\,M_w\pm\frac{W_w}{2}.
\end{equation}

\begin{lemma}\label{lem:info}
For every $p\in[l,r]$, the Fisher information of one observation from an arm with propensity $p$ about $t$ at $t=0$ is
\[
I(p)=4\Big\{\frac{\dot T(p)^2}{p}+\frac{\dot C(p)^2}{1-p}\Big\}\le 4\,c(p),
\]
with the convention that a term whose numerator and denominator are both zero is zero, and with equality at every breakpoint with $Q_j>0$.
\end{lemma}

\begin{proof}
An observation falls in one of the categories $(D,Y)=(1,1),(1,0),(0,1),(0,0)$ with probabilities $T_t(p)$, $p-T_t(p)$, $C_t(p)$ and $1-p-C_t(p)$, which at $t=0$ are $p/2,p/2,(1-p)/2,(1-p)/2$ and whose derivatives are $\dot T(p),-\dot T(p),\dot C(p),-\dot C(p)$. The sum of squared derivatives divided by probabilities gives the expression for $I(p)$. At a breakpoint with $Q_j>0$, $\dot T_j^2/t_j+\dot C_j^2/(1-t_j)=c_j\{t_j(a^0_j)^2+(1-t_j)(b^0_j)^2\}/Q_j^2=c_j$. Between two breakpoints write $p=(1-\lambda)t_j+\lambda t_{j+1}$. The function $(x,y,s)\mapsto x^2/s+y^2/(1-s)$, extended by its closure at $s=0$ and $s=1$, is jointly convex, because each term is the perspective of a square, and $\dot T$, $\dot C$ and $p$ are all linear in $\lambda$, so that
\[
\frac{\dot T(p)^2}{p}+\frac{\dot C(p)^2}{1-p}\le(1-\lambda)\,c_j+\lambda\,c_{j+1}\le c(p),
\]
where the last inequality is the concavity of $c$.
\end{proof}

For the average treatment effect only the interior region $(l,r)$ moves, with $m_1=\tfrac12+t\sqrt{r\,c(r)}/(r-l)$ and $m_0=\tfrac12-t\sqrt{(1-l)\,c(l)}/(r-l)$, and the lemma reduces to the inequalities $p\ge\lambda r$ and $1-p\ge(1-\lambda)(1-l)$ for $p=\lambda r+(1-\lambda)l$. The lemma is the reason why interior arms do not help, since no arm, interior or not, provides more than $4c(p)$ units of information per observation about the least favorable direction, and the direction itself does not depend on the design of the competing researcher. The active breakpoints attain the bound, but they need not be the only propensities that do. When two consecutive interior breakpoints have $a^0_j=b^0_j$ of the same sign and the cost is constant, the bound holds with equality on the whole cell between them, so that the breakpoint design attains the frontier without being the only design that does. Summing over the observations of any design that satisfies the budget,
\begin{equation}\label{eq:infobound}
I_B=\sum_kn_k\,I(p_k)\le 4\sum_kn_kc(p_k)\le 4B .
\end{equation}

\begin{lemma}\label{lem:lan}
Fix $h>0$ and a sequence of designs that satisfy the budget, and let $\mathbb P_B^{\pm}$ be the distributions of the data under $P^{+}_{h/\sqrt B}$ and $P^{-}_{-h/\sqrt B}$. Along any subsequence on which $I_B/B\to I$, the smallest sum of the two error probabilities of a test between $\mathbb P_B^+$ and $\mathbb P_B^-$ converges to $2\Phi(-h\sqrt I)$, which is at least $2\Phi(-2h)$.
\end{lemma}

\begin{proof}
The data distribution depends only on $t$, so write $\mathbb P_{B,t}$. Since $|\dot T(p)|\le p\|\delta_1\|_\infty$ and $|\dot C(p)|\le(1-p)\|\delta_0\|_\infty$, the score of one observation, which is one of $\pm2\dot T(p)/p$ and $\pm2\dot C(p)/(1-p)$, satisfies $|s_i|\le S=2K_\delta$ for every attainable propensity, and since the category probabilities are linear in $t$, the log likelihood ratio of one observation is exactly $\log(1+t\,s_i)$. Using $|\log(1+x)-x+x^2/2|\le|x|^3$ for $|x|\le 1/2$ and the fact that the number of observations is at most $B/\underline c$,
\[
\log\frac{d\mathbb P_{B,u/\sqrt B}}{d\mathbb P_{B,0}}=u\,Z_B-\frac{u^2}{2B}\sum_is_i^2+R_B(u),\qquad Z_B=\frac1{\sqrt B}\sum_is_i ,\qquad |R_B(u)|\le\frac{|u|^3S^3}{\underline c\sqrt B},
\]
uniformly in the design and in $u$ on compact sets. Under $\mathbb P_{B,0}$ the scores are independent with mean zero and $E\,s_i^2=I(p_i)$, and the variance of $\sum_is_i^2/B$ is at most $S^4/(\underline cB)$, so that $\sum_is_i^2/B-I_B/B\to 0$ in mean square. If $I>0$, the Lindeberg condition holds because $|s_i|/\sqrt B\le S/\sqrt B$, and $Z_B$ converges in distribution to $N(0,I)$. If $I=0$, then $E\,Z_B^2=I_B/B\to 0$ and $Z_B\to 0$ in mean square. In both cases the log likelihood ratio of $\mathbb P_{B,-h/\sqrt B}$ against $\mathbb P_{B,0}$ converges jointly with $Z_B$ to $(Z,-hZ-h^2I/2)$ with $Z\sim N(0,I)$, and since $E\exp(-hZ-h^2I/2)=1$, the sequences are mutually contiguous. The log likelihood ratio of $\mathbb P_B^+$ against $\mathbb P_B^-$ is the difference of the expansions at $u=h$ and $u=-h$, in which the quadratic terms cancel, so that it equals $2hZ_B+o_P(1)$, and by Le Cam's third lemma, under $\mathbb P_B^-$ it converges to $N(-2h^2I,4h^2I)$, which is the point mass at zero when $I=0$. The smallest sum of error probabilities equals $E_{\mathbb P_B^-}\min\{1,d\mathbb P_B^+/d\mathbb P_B^-\}$, and since $x\mapsto\min(1,e^x)$ is bounded and continuous, it converges to $E\min(1,e^G)$ with $G\sim N(-\sigma^2/2,\sigma^2)$ and $\sigma=2h\sqrt I$, which is $2\Phi(-\sigma/2)=2\Phi(-h\sqrt I)$. By \eqref{eq:infobound}, $I\le 4$.
\end{proof}

\begin{proof}[Proof of Theorem~\ref{thm:minimax}]
For part (i), suppose that the conclusion fails. Then there are $h$ with $2h<z_{1-\alpha}$ and a subsequence along which $L_B<W_w+2hM_w/\sqrt B$, and passing to a further subsequence I can assume that $I_B/B\to I\in[0,4]$. By \eqref{eq:lfvalues}, the targets under $P^+_{h/\sqrt B}$ and $P^-_{-h/\sqrt B}$ are $\theta_+=W_w/2+hM_w/\sqrt B$ and $\theta_-=-W_w/2-hM_w/\sqrt B$, whose distance is larger than $L_B$, so that on the event $E_B=\{|CI_B|\le L_B\}$ no realization of $CI_B$ contains both. The test that chooses $\mathbb P_B^+$ when $CI_B$ contains $\theta_+$ has a sum of error probabilities that is at most $\Pr_+(\theta_+\notin CI_B)+\Pr_-(\theta_-\notin CI_B)+\Pr_-(E_B^c)$, which by \eqref{eq:honest} and the length condition is at most $2\alpha+o(1)$. By Lemma~\ref{lem:lan} the same sum is at least $2\Phi(-2h)+o(1)$, and $2\Phi(-2h)>2\alpha$ because $2h<z_{1-\alpha}$, which is a contradiction.

For part (ii), the design satisfies the budget because $\sum_jn_jc_j\le B\sum_jq_jc_j$ and $\sum_jq_jc_j=\sum_j\sqrt{c_j}Q_j/M_w=1$. For budgets small enough that some breakpoint with $Q_j>0$ receives no observation, the procedure reports the interval of all values compatible with the bounds on the outcomes, which does not affect the limits. Breakpoints with $Q_j=0$ do not enter the estimator. The estimator has worst-case bias $W_w/2$ and worst-case standard deviation $\bar\sigma_B=\{\sum_{j:Q_j>0}Q_j^2/(4n_j)\}^{1/2}$, and since $n_j=Bq_j+O(1)$, $\bar\sigma_B=M_w/(2\sqrt B)\,\{1+O(B^{-1})\}$. Every active breakpoint receives a number of observations proportional to $B$ and the coefficients are fixed, so that $\Delta_B=O(B^{-1/2})$ and Lemma~\ref{lem:akcoverage} gives honesty. For the length, $s_B=\bar b/\bar\sigma_B=(W_w\sqrt B/M_w)\{1+O(B^{-1})\}\to\infty$, and $\chi_\alpha(s)-s\to z_{1-\alpha}$ when $s\to\infty$, because $\Phi(\chi_\alpha(s)-s)-\Phi(-\chi_\alpha(s)-s)=1-\alpha$ and the second term vanishes. Therefore $L_B=2\bar\sigma_B\chi_\alpha(s_B)=W_w+2z_{1-\alpha}\bar\sigma_B+o(\bar\sigma_B)=W_w+z_{1-\alpha}M_w/\sqrt B+o(B^{-1/2})$.
\end{proof}

The lower bound also holds when the incentive is randomized at the individual level, which is how the continuous designs of Section~\ref{sec:results} are implemented. Suppose that $n_B$ participants receive propensities $P_i$ drawn independently, not necessarily from the same distribution, on $[l,r]$, independently of the potential outcomes and of $U$ and before the experiment begins, with expected cost $\sum_iE\,c(P_i)\le B$. The distribution of $P_i$ does not depend on $t$, so that it cancels from the likelihood ratio, the score of the observation $(P_i,D_i,Y_i)$ is still bounded by $S$, and its information is $E\,I(P_i)\le 4E\,c(P_i)$ by Lemma~\ref{lem:info}. Since $n_B\le B/\underline c$, the proof of Lemma~\ref{lem:lan} applies without change to the observations $(P_i,D_i,Y_i)$, with $I_B=\sum_iE\,I(P_i)\le 4B$, and part (i) of the theorem holds for these designs. The same conclusion holds when the whole design, including the number of participants, is drawn at random before the experiment with an expected cost of at most $B$. Conditional on the realized design the information per unit of budget $J_B$ satisfies $E\,J_B\le 4$, the limiting smallest sum of errors $2\Phi(-h\sqrt{J_B})$ is convex and decreasing in $J_B$, and Jensen's inequality gives $E\,2\Phi(-h\sqrt{J_B})\ge 2\Phi(-2h)$, where the approximation is made uniform as follows. For a fixed $K$, the expansion of Lemma~\ref{lem:lan} is uniform over designs whose realized cost is at most $KB$, because the score stays bounded and the number of participants is at most $KB/\underline c$, and the information per unit of budget then lies in the compact interval $[0,4K]$, so that the subsequence argument of that lemma approximates the conditional sum of errors uniformly on this event. By Markov's inequality the realized cost exceeds $KB$ with probability at most $1/K$, and I let $K\to\infty$ after taking the limit in $B$.

The lower bound also covers a researcher who does not know the propensities and learns them from an independent pilot that records only the incentives and the treatment decisions, then chooses the main design and the interval from the pilot and the main sample. The two data-generating processes of the least favorable pair have the same propensity function, so the distribution of such a pilot is the same under both and depends only on that function. A researcher who knows the propensity function can draw an artificial pilot from it before the experiment, without spending any budget on it, and then apply the same rule for the main design and the interval. For every data-generating process with that propensity function, the joint distribution of the pilot, the design, the data and the interval is the same as for the original procedure, so if the original procedure is uniformly honest the simulated one is honest over these processes, and its main design is drawn at random before the experiment with a cost of at most $B$. By the previous paragraph its length satisfies the lower bound, and so does the length of the original procedure. The same argument applies to a pilot that elicits bids when the distribution of the bids is determined by the propensity function, and it does not apply to designs that use the outcomes of earlier participants to choose later arms.

\paragraph{The running example under restricted support.} The second result concerns $w(u)=u$ when the attainable propensities are $[0,H]$ with $0<H<1$, which is the setting of Table~\ref{tab:gap}. The argument above does not apply directly, because part of the width of the identified set comes from the untreated response of the individuals who never take the treatment, whose integral $C(H)$ the experiment observes. Let
\[
W_H=\frac{1-H^2}{2}+\frac{(1-H)^2}{4},\qquad Q_H=\Big\{H^3+\frac{(1-H)^3}{4}\Big\}^{1/2},\qquad M_H=\int_0^H\sqrt{c(p)}\,dp+\sqrt{c(H)}\,Q_H ,
\]
where $W_H$ is the worst-case width of Section~\ref{sec:identification} for a dense set of arms on $[0,H]$, which is the infimum of the worst-case width over finite designs and is not attained by any of them, and assume that $c$ is concave on $[0,H]$ with $0<\underline c\le c\le\overline c$. Then $d=\sqrt c$ is also concave and bounded, so that it has bounded variation and is Riemann integrable even when it jumps at $0$ or at $H$. The atom uses the actual value $c(H)$ and not its limit from the left, because the price of experimenting exactly at $H$ can differ from the price of experimenting near it.

\begin{theorem}\label{thm:minimaxu}
Suppose that $0<\alpha<1/2$, that $w(u)=u$ and that the attainable support is $[0,H]$ with $0<H<1$. Then in the full model with known propensities, any uniformly asymptotically honest confidence procedure with length bound $L_B$ satisfies $\liminf_{B\to\infty}\sqrt B\,(L_B-W_H)\ge z_{1-\alpha}M_H$, and the bound is attained by a sequence of deterministic designs on a grid of $K_B=\lfloor B^{3/4}\rfloor$ cells of $[0,H]$ with the interval of Lemma~\ref{lem:akcoverage}.
\end{theorem}

\begin{proof}
For the lower bound, consider first the region $(H,1]$. Given $x=\int_H^1m_0$, the smallest and largest values of $\int_H^1u\,m_0(u)\,du$ over responses with values in $[0,1]$ are $Hx+x^2/2$ and $x-x^2/2$, attained by concentrating the untreated response on the lowest and on the highest values of $u$, so that the contribution of this region to the width is $(1-H)x-x^2$, which is largest at $x_0=(1-H)/2$. Fix a partition $0=p_0<p_1<\dots<p_J=H$ with $J\ge 2$, let $d(p)=\sqrt{c(p)}$, and set $\dot T_j=-p_jd(p_j)$ and $\dot C_j=-(1-p_j)d(p_j)$ for $j<J$, and $\dot T_J=d(H)H^2/Q_H$ and $\dot C_J=-d(H)(1-H)^2/(2Q_H)$. Let $\dot T$ and $\dot C$ interpolate these values linearly, and let $\delta_1=\dot T'$ and $\delta_0=-\dot C'$ be the piecewise constant perturbations on $[0,H]$ that generate them. At every node $\dot T_j^2/p_j+\dot C_j^2/(1-p_j)=c(p_j)$, so that the argument of Lemma~\ref{lem:info} gives $I(p)\le 4c(p)$ on $[0,H]$. For the score bound of Lemma~\ref{lem:lan}, let $\tilde\delta_0$ be equal to $\delta_0$ on $(0,H)$ and to $\dot C_J/(1-H)$ on $(H,1)$, so that $\dot C(p)=\int_p^1\tilde\delta_0$ and $|\dot C(p)|\le(1-p)\|\tilde\delta_0\|_\infty$ for $p\le H$. This auxiliary function describes the derivative of the observed moments and not of the response functions in the tail, which are not linear in $t$, and only the moments enter the likelihood. Let $K_\delta=\max(\|\delta_1\|_\infty,\|\tilde\delta_0\|_\infty)$ and restrict $t$ to $|t|\le\min\{1/(2K_\delta),(1-H)/(2|\dot C_J|)\}$, with the second term omitted when $\dot C_J=0$, so that the responses on $[0,H]$ stay in $[0,1]$ and $x_t$ stays in $[0,1-H]$. The process $P_t^\pm$ has $m_1=\tfrac12+t\delta_1$ and $m_0=\tfrac12+t\delta_0$ on $[0,H]$, and on $(H,1]$ it has $m_1^+=1$, $m_1^-=0$, $m_0^+=\mathbf 1\{H<u<H+x_t\}$ and $m_0^-=\mathbf 1\{1-x_t<u\le 1\}$, where $x_t=x_0+t\dot C_J$. Both processes reproduce the moments $T_t(p)=p/2+t\dot T(p)$ and $C_t(p)=(1-p)/2+t\dot C(p)$ for every $p\in[0,H]$, so that the data distribution is again linear in $t$ and Lemma~\ref{lem:lan} applies. Direct integration gives
\[
\theta(P_t^\pm)=t\,M_{\mathcal G}\pm\frac12\big\{W_H-t^2\dot C_J^2\big\},\qquad M_{\mathcal G}=H\dot T_J-\frac{1-H}{2}\dot C_J-\int_0^H(\dot T+\dot C)\,dp ,
\]
so that the width falls only at the second order in $t$, because $x_0$ maximizes the width of the tail. The distance between the targets at $t=\pm h/\sqrt B$ is $W_H+2hM_{\mathcal G}/\sqrt B-h^2\dot C_J^2/B$, and the proof of part (i) of Theorem~\ref{thm:minimax} gives $\liminf\sqrt B(L_B-W_H)\ge z_{1-\alpha}M_{\mathcal G}$ for every fixed partition. The atom contributes $H\dot T_J-(1-H)\dot C_J/2=d(H)\{H^3+(1-H)^3/4\}/Q_H=d(H)Q_H$. The function $-(\dot T+\dot C)$ equals the linear interpolation of $d$ at the nodes except on the last cell, where it is bounded, and since $d$ has bounded variation, its integral differs from $\int_0^Hd(p)\,dp$ by at most a constant times the mesh, so that $M_{\mathcal G}=M_H+O(\mathrm{mesh})$. The order of the limits matters, because the slopes of the perturbations grow when the partition is refined, and the argument only uses them for a fixed partition.

For the upper bound, let $\Delta=H/K$ and $p_k=k\Delta$ for $k=0,\dots,K$, and let $f$ and $h$ be equal to the midpoint of each cell on $[0,H]$, with $f=0$ and $h=(1+H)/2$ on $(H,1]$. The corresponding coefficients are $a_k=-\Delta$ for $0<k<K$, $a_K=H-\Delta/2$, $b_0=-\Delta/2$, $b_k=-\Delta$ for $0<k<K$ and $b_K=-(1-H+\Delta)/2$, and the worst-case bias is $\{W_H+H^2/(2K)\}/2$, since the midpoint is the best constant on each cell and the tail contributes $(1-H^2)/2$ and $(1-H)^2/4$. With $Q_k$ defined as before and the allocation $n_k=\lfloor Bq_k\rfloor$, $q_k=Q_k/\{\sqrt{c(p_k)}\sum_m\sqrt{c(p_m)}Q_m\}$, the sum $\sum_k\sqrt{c(p_k)}Q_k$ is a Riemann sum that converges to $M_H$ when $K\to\infty$, because $Q_k=\Delta$ for interior arms and $Q_K\to Q_H$. The sum is $M_H+O(K^{-1})$ because $d$ has bounded variation and $Q_K=Q_H+O(K^{-1})$. With $K_B=\lfloor B^{3/4}\rfloor$, every arm below $H$ receives a sample of order $B/K_B=B^{1/4}$, while the arm at $H$ receives a sample of order $B$, so that every term $\max(|a_k|,|b_k|)/n_k$ is $O(B^{-1})$ and $\Delta_B=O(B^{-1/2})$. Rounding loses a fraction $O(K_B/B)$ of the budget and the bias term $H^2/(2K_B)$ is $o(B^{-1/2})$. For budgets small enough that some arm receives no observation, the procedure reports the interval of all values compatible with the bounds on the outcomes. Lemma~\ref{lem:akcoverage} and the argument of part (ii) of Theorem~\ref{thm:minimax} give honesty and $L_B=W_H+z_{1-\alpha}M_H/\sqrt B+o(B^{-1/2})$.
\end{proof}

The grid shows that the frontier can be attained without randomizing the propensities, but it approaches the frontier slowly, because the interpolation error of order $\sqrt B/K$ and the rounding loss of order $K/B$ only balance at a relative error of order $B^{-1/4}$. When the cost of each propensity is known, the continuous design itself can be run with a strict budget by stratifying the draws of the propensities. Let $S_H=\int_0^Hc^{-1/2}+Q_H/\sqrt{c(H)}$, let $\rho^*$ have density $1/\{S_H\sqrt{c(p)}\}$ on $(0,H)$ and an atom of mass $Q_H/\{S_H\sqrt{c(H)}\}$ at $H$, let $F$ be its distribution function and $\mu_c=M_H/S_H$ its expected cost, and let $V_c$ be the total variation of $c$ on $[0,H]$.

\begin{corollary}\label{cor:stratified}
Under the assumptions of Theorem~\ref{thm:minimaxu}, let $B$ be large enough that $n_B=\lfloor(B-V_c)/\mu_c\rfloor\ge1$ and give participant $i=1,\dots,n_B$ the propensity $P_i=F^{-1}(V_i)$, where the $V_i$ are independent and $V_i$ is uniform on $((i-1)/n_B,i/n_B)$. With the estimator of Section~\ref{sec:inference} for the coefficient measures $\mathsf a=-dp+H\delta_H$ and $\mathsf b=-dp-\tfrac{1-H}{2}\delta_H$ and the density $\rho^*$, the realized cost is at most $B$ with probability one, the worst-case bias is $W_H/2$, the worst-case variance is $S_HM_H/(4n_B)$, the interval of Lemma~\ref{lem:akcoverage} is uniformly asymptotically honest, and its length is $W_H+z_{1-\alpha}M_H/\sqrt B+O(B^{-3/2})$. The coverage holds over the draws of the propensities and the participants together, and not conditionally on each realization of the propensities.
\end{corollary}

\begin{proof}
The average over participants of $E\,g(P_i)$ equals $\int_0^1g(F^{-1}(v))\,dv=E_{\rho^*}g(P)$ for every integrable $g$, so that the expectation of the estimator is the same as with independent draws from $\rho^*$, which gives the bias $W_H/2$ of the coefficient measures. The terms are independent, so that the variance is at most $n_B^{-2}\sum_iE\,X_i^2=E_{\rho^*}X^2/n_B$, which is $S_HM_H/(4n_B)$ at the worst case, with equality when every response function equals one half because then each term has mean zero given its stratum. The function $c\circ F^{-1}$ has total variation at most $V_c$, and the cost of participant $i$ differs from $n_B$ times the integral of $c\circ F^{-1}$ over its stratum by at most the oscillation of that function on the stratum, so that the realized cost is at most $n_B\mu_c+V_c\le B$. The importance weights are bounded, so that $\Delta_B=O(B^{-1/2})$ and Lemma~\ref{lem:akcoverage} gives honesty. Finally $n_B=B/\mu_c+O(1)$ gives $\bar\sigma_B=M_H\{1+O(B^{-1})\}/(2\sqrt B)$, and the excess of $\chi_\alpha(s)$ over $s+z_{1-\alpha}$ vanishes exponentially in $s$, which gives the length.
\end{proof}

The guarantee on the budget concerns the known cost $c(p)$ of offering each propensity. If $c(p)$ is only the expected cost of a subsidy that is paid when the participant takes the treatment, the realized monetary cost is still random. The design with a gap in Figure~\ref{fig:alloc} and the dense design of Theorem~\ref{thm:minimaxu} answer different questions, since the first minimizes the criterion \eqref{eq:criterion} at a fixed budget, while the second attains the first-order frontier when the budget grows, and I do not claim that the first converges to the second in any particular way. With full support the width is zero and the same construction, with $\dot T_J=\sqrt{c(1)}$ and $\dot C_J=0$, only gives the bound $z_{1-\alpha}\{\sqrt{c(1)}+\int_0^1\sqrt c\}$ for $\sqrt B\,L_B$, while the unbiased design attains the same expression with $z_{1-\alpha/2}$, so that the two-point argument is not sharp for a point-identified target.

Both results use the concavity of the cost in an essential way, through the inequality $(1-\lambda)c(t_j)+\lambda c(t_{j+1})\le c(p)$ in Lemma~\ref{lem:info}, so that they do not certify the designs computed with the convex cost $1+9p^2$ elsewhere in the paper, which remain optimal for the criterion \eqref{eq:criterion} only.

\section{Numerical implementation and additional results}\label{app:numerical}
\setcounter{table}{0}\renewcommand{\thetable}{C.\arabic{table}}\renewcommand{\theHtable}{C.\arabic{table}}

This appendix describes the numerical implementation of Section~\ref{sec:inference} and collects the results that support the figures of the main text.

The certified bound on the worst-case bias over the set $\mathcal C$ of Section~\ref{sec:inference} is computed as follows. Because $f$ and $h$ are step functions whose levels change only at the arms, this supremum is a maximum over ordered sequences of propensities of a sum of terms that each depend on two neighboring propensities, and I compute it by dynamic programming on a grid, adding the grid spacing times $\tfrac12\sum_k(|a_k|+|b_k|)$ so that the result is still an upper bound. To choose the design against the whole set of propensities, I add, one at a time, the propensities at which the dynamic program finds the bias of the current design to be largest, with a master problem that integrates the bias exactly for every configuration it has stored. The exact optimum of this restricted problem is a lower bound on the optimal criterion, but the value that the solver reports only approximates it and is not certified by a dual solution. The certified bias and the variance bound give an upper bound at the coefficients that the procedure returns, and I report the difference between this upper bound and the value of the solver as a numerical gap that describes the progress of the optimization, not as a certified distance to the optimum. The interval uses the certified bias of the returned coefficients whether or not the optimization converges.

The coverage simulation of Section~\ref{sec:inference} fixes each design before any outcome is drawn. The designs cover the running example with full support and equal costs, the same target with the convex cost function, the support $[0,0.7]$ in which the optimal design has an interval without arms, the average treatment effect with the support $[0.035,0.355]$ of the chlorine experiment, and the narrow contrast between the propensities $0.8$ and $0.9$ in which the direct experiment is not optimal at small budgets. For each design and each budget between 50 and 10{,}000, I simulate 10{,}000 experiments under twelve data-generating processes, which include the process with the largest variance, the two processes that attain the largest bias in each direction, mixtures of these processes with weights between 0.25 and 0.9, and a process with smooth heterogeneous responses. When the worst-case response is not unique, the processes set it to one half, which is a natural choice but does not in general maximize the variance among the processes with the largest bias. For the chlorine target I add the two processes that attain the largest bias and the largest variance at the same time, which exist because the arms of that design sit at the ends of the support. The response functions are constant on the cells of a partition of the resistance into 10{,}000 intervals whose endpoints include every candidate propensity, so that the observable moments of each process are integrated exactly, and the binary outcomes in each arm are drawn from the multinomial distribution implied by \eqref{eq:moments}.

I compare five implementations of the designs of Section~\ref{sec:results}. If the optimal allocation over 101 candidate propensities is rounded down to integer sample sizes, most arms receive no observation, and with a budget of 50 the design for the running example keeps a single arm, spends 20 of the 50 units and gives an interval of length 0.96 with the critical value of \citet{armstrong2018optimal}, close to the length 1 of the trivial interval. Spending the leftover budget, first on the arms that rounding left empty and then on the arms where an additional observation reduces the variance most per unit of cost, shortens the interval to 0.68, and computing the coefficients again for the integer sample sizes, which keeps the bias and the variance of the design actually run in balance, shortens it to 0.56. Individual randomization gives 0.41, and the implementation that stratifies the draws from the optimal propensity distribution as in Corollary~\ref{cor:stratified}, which draws the propensities of the participants from the strata of the optimal distribution and therefore never exceeds the budget, gives the same 0.41. With a budget of 100 the five implementations give 0.95, 0.44, 0.36 and 0.31, the last for both individual and stratified randomization, and with the convex cost function the rounded design has no arm at all at budgets of 50 and 100 and is still longer than individual randomization at a budget of 1{,}000 (0.29 against 0.24). The differences shrink quickly as the budget grows. With equal costs and a budget of 300 the rounded design is still about 20 percent longer than individual randomization, while the other implementations are within 3 percent of it, and with a budget of 1{,}000 all lengths are within 0.004 of each other, as they are with the convex cost at a budget of 10{,}000. For the chlorine target the design has only two arms and the implementations differ by less than 0.01 at every budget, and with a budget of 100 the reallocated design has length 0.940, which coincides with the first-order approximation $W+z_{1-\alpha}M/\sqrt B$ of Theorem~\ref{thm:frontier} at that budget. For the narrow contrast with budgets of 50 and 100 the design that minimizes the criterion is the null design, which does not improve on the trivial interval, and the procedure reports the trivial interval without running arms, a decision that I take before the allocation and not after rounding it.

In the simulation with known propensities, across all designs, budgets and processes, the smallest coverage of the interval of Proposition~\ref{prop:coverage} is 0.96, except for the narrow contrast with a budget of 10{,}000, where the design is almost unbiased and the interval nearly coincides with the one that uses the critical value of \citet{armstrong2018optimal}, with coverage between 0.944 and 0.947. The smallest coverage of the latter is 0.944, except for the rounded design with a budget of 50, which falls to 0.937 for the running example and 0.942 for the support $[0,0.7]$ because the single arm left after rounding has too few observations for the normal approximation. The finite-sample interval has coverage of at least 0.99 everywhere. Each coverage is estimated with a simulation standard error of about 0.002 and the reported values are minima over twelve or fourteen processes and five implementations, so that values of 0.944 and 0.945 are compatible with exact coverage, but the values of 0.937 and 0.942 for the rounded designs are real departures from the nominal level, which arise because a single arm with few observations carries the whole estimator. The finite-sample interval pays for its guarantee with a length that is between 2 and 70 percent larger with fixed arms and up to 94 percent larger with individual randomization, so I use the interval of \citet{armstrong2018optimal} in the design comparisons when the relative influence $\Delta_B$ of the design is small, and I report the finite-sample interval next to it.

In the simulation with unknown propensities, for the running example the smallest coverage over the fixed processes is between 0.93 and 0.99 with the raw estimates and above 0.97 with the isotonic ones, but when the processes are chosen against the design actually run it falls to between 0.59 and 0.93 and between 0.82 and 0.93. For the chlorine target the coverage over the fixed processes is between 0.001 and 0.36 with the raw estimates and between 0.48 and 0.71 with the isotonic ones, so that knowing the shape of the take-up curve does not control the error in the propensities at the ends of the support, which are the ones that matter for this target. The noisy estimates enter both the choice of the design and the bounds of its interval, and the simulation does not separate the two effects. The robust procedures have an observed coverage of at least 0.953 in every case, also when the processes are chosen against the design actually run, and their coverage over the fixed processes is close to one, which shows how conservative they are in these examples.

In the simulation with a pilot, for the robust designs the numerical gap is at most 0.0007, which is the size of the grid margin, although in 5 of the 100 optimizations for the running example with a pilot of 40 percent and a budget of 10{,}000 the solver reported reduced accuracy, which affects only this gap because the bias of the design is certified afterwards. The largest relative influence $\Delta_B$ is 0.49 across all procedures, at most 0.43 for the post hoc corrections and at most 0.20 for the designs chosen against the band. The mean length after intersecting the intervals with the range of the parameter favors procedures whose intervals extend beyond that range, and with this measure the post hoc correction over the ordered propensities for the chlorine target is slightly shorter than the benchmark at a budget of 10{,}000, so the comparison depends on which length the researcher cares about.

I checked both theorems of Appendix~\ref{app:minimax} numerically. For the step weights, I drew 2,000 random weights, supports, breakpoints and concave cost functions, of which 1,576 satisfied the separation and positivity conditions of the theorem, and for these the largest value of $I(p)/\{4c(p)\}$ on a fine grid is one, attained at the breakpoints. For $w(u)=u$ with $H\in\{0.5,0.7,0.9\}$ and costs equal to one or to $1+3\sqrt p$, I built the response functions of the subfamily explicitly and computed the moments and the targets by direct integration, without using the coefficients of the estimator. The observed moments of $P_t^+$ and $P_t^-$ coincide to $10^{-16}$, the width equals $W_H-t^2\dot C_J^2$ to the same precision, the information ratio never exceeds one, and $M_{\mathcal G}$ rises toward $M_H$ as the partition is refined, from 1.230 with 10 cells to 1.291 with 1,000 cells against $M_H=1.291$ for $H=0.7$ and equal costs. With a cost equal to two below $H$ and to one at $H$, $M_{\mathcal G}$ converges to $\sqrt2H+Q_H$, which confirms that the atom uses $c(H)$. For the grid design of the upper bound, the ratio of $\sqrt B\,(L_B-W_H)$ to $z_{1-\alpha}M_H$ falls from between 1.02 and 1.15 at a budget of 10,000 to between 1.006 and 1.03 at a budget of $10^6$. For the stratified design of Corollary~\ref{cor:stratified} the same ratio is between 1.000 and 1.03 already at a budget of 300 and below 1.003 at a budget of 1,000, the realized cost never exceeded the budget in 2,000 draws for each case, and in 4,000 simulated experiments at each end of the identified set the coverage of the 95 percent interval was between 0.944 and 0.957 at budgets of 300 and 1,000. For a decreasing step weight with equal costs, the information ratio equals one on the whole cell between two interior breakpoints, as noted after Lemma~\ref{lem:info}. For the support $[0.035,0.355]$ of the chlorine experiment with equal costs, the two-arm design with the allocation of Theorem~\ref{thm:minimax}, which gives 38 percent of the budget to the coupon arm, has length 1.051, 0.941 and 0.762 at budgets of 50, 100 and 1,000, against 1.047, 0.940 and 0.762 for the first-order frontier, so that the arms of that experiment can implement a design whose length is close to the frontier already at small budgets, although the frontier is an asymptotic benchmark and not a finite-sample bound.

Table~\ref{tab:gap} reports the optimal full-model design for $w(u)=u$ with equal costs when the largest attainable propensity is $H$, for three values of $H$ and three budgets. In every case the design has a continuum of arms from zero to a cutoff, no arm between the cutoff and $H$, and an atom at $H$, and the scalar equation of Proposition~\ref{prop:gap} has exactly one solution in $(0,H)$, which satisfies all the conditions of the proposition.

\begin{table}[H]
\centering
\caption{Optimal design with restricted support}\label{tab:gap}
\resizebox{\textwidth}{!}{%
\begin{tabular}{cccccc}
\hline
Largest propensity $H$ & Budget $B$ & Last interior arm & Gap & Budget share at $H$ & Length \\
\hline
0.5 & 50 & 0.469 & 0.031 & 0.351 & 0.652 \\
0.5 & 100 & 0.465 & 0.035 & 0.394 & 0.596 \\
0.5 & 1,000 & 0.482 & 0.018 & 0.433 & 0.491 \\
0.7 & 50 & 0.616 & 0.084 & 0.375 & 0.576 \\
0.7 & 100 & 0.632 & 0.068 & 0.409 & 0.499 \\
0.7 & 1,000 & 0.675 & 0.025 & 0.446 & 0.355 \\
0.9 & 50 & 0.837 & 0.063 & 0.396 & 0.498 \\
0.9 & 100 & 0.857 & 0.043 & 0.433 & 0.397 \\
0.9 & 1,000 & 0.887 & 0.013 & 0.475 & 0.202 \\
\hline
\end{tabular}}
\begin{minipage}{0.9\textwidth}
\vspace{0.5em}
\footnotesize Notes. Full model, $w(u)=u$, equal costs, attainable support $[0,H]$, 401 candidate propensities. The last interior arm is the largest propensity below $H$ with a nonzero coefficient, and the gap is the distance between that arm and $H$. Length is the criterion in equation \eqref{eq:criterion} with a 95 percent critical value.
\end{minipage}
\end{table}

Table~\ref{tab:expost} reports the estimated bounds and the confidence intervals of Figure~\ref{fig:expost}. The estimated bounds and the two kinds of interval are those described in Section~\ref{sec:applications}, and the clusters are compounds in Ghana, households in Mwanza and coverage areas of community health workers in Neno.

\begin{table}[H]
\centering
\caption{Inference after the experiment, estimated identified sets and confidence intervals}\label{tab:expost}
\resizebox{\textwidth}{!}{%
\begin{tabular}{lcccccc}
\hline
 & \multicolumn{3}{c}{Average treatment effect} & & \multicolumn{2}{c}{$w(u)=u$} \\
 & Estimated set & Delta & Finite & & Estimated set & Delta \\
\hline
Ghana, three prices & $[-0.253,\ 0.010]$ & $[-0.345,\ 0.092]$ & $[-0.497,\ 0.254]$ & & $[-0.091,\ 0.056]$ & $[-0.129,\ 0.116]$ \\
Ghana, seventeen prices & $\{-0.100\}$ & & $[-0.544,\ 0.345]$ & & & \\
Malawi, Mwanza & $[-0.212,\ 0.468]$ & $[-0.256,\ 0.534]$ & $[-0.350,\ 0.606]$ & & $[-0.109,\ 0.404]$ & $[-0.129,\ 0.426]$ \\
Malawi, Neno & $[-0.107,\ 0.625]$ & $[-0.148,\ 0.684]$ & $[-0.373,\ 0.891]$ & & $[-0.067,\ 0.446]$ & $[-0.083,\ 0.461]$ \\
\hline
\end{tabular}}
\begin{minipage}{0.95\textwidth}
\vspace{0.5em}
\footnotesize Notes. Estimated sets evaluate the sharp bounds implied by the arm moments in the full model at the raw means of $D$, $DY$ and $(1-D)Y$ in each arm. Delta intervals use a cluster-robust delta-method standard error for each bound and cover the whole identified set with asymptotic probability at least 0.95. Finite intervals apply Hoeffding's inequality to the clusters of the two extreme arms, one side for each bound, guarantee coverage of at least 0.95 under independent clusters and the maintained model, and are intersected with $[-1,1]$. Clusters are compounds in Ghana, households in Mwanza and coverage areas of community health workers in Neno. In the seventeen-price group the delta interval is omitted because it undercovers in simulations with arms of this size, and the set for $w(u)=u$ is omitted because the raw moments give a lower bound above the upper bound.
\end{minipage}
\end{table}

Table~\ref{tab:coverage} reports the coverage of the intervals after the experiment in simulations. The delta intervals of Section~\ref{sec:applications} take the set of arms as fixed, and they require that the arm means satisfy a central limit theorem across clusters, that their cluster covariance is estimated consistently and that the resulting asymptotic variance of each estimated bound is positive. With two arms of the size of those in Mwanza, or with five arms of one hundred observations and tied propensities, the delta and bootstrap intervals cover the identified set in 94 to 95 percent of the samples. With seventeen arms of about twenty observations and a take-up curve like the one of the bidding group, they cover it in only 83 to 91 percent. For the average treatment effect with propensities of exactly zero and one at the ends, the estimator reduces to a difference between two binomial proportions, and the exact coverage of the delta interval, computed by enumerating all the possible counts, is 0.870, so that the shortfall comes from the normal approximation with rare binary outcomes and small arms and not from simulation error. For $w(u)=u$ the bounds are quadratic in the arm means, and their estimates have a second-order bias equal to half the trace of the product of the Hessian and the variance of the means, which accumulates over many small arms and contributes to the frequent reversal of the estimated bounds. In the bidding group the raw lower bound for $w(u)=u$ is 0.004 and the raw upper bound is $-0.006$, and the delta, multiplier and finite-sample intervals would have lengths 0.263, 0.306 and 1.000. I report these numbers as diagnostics and not as inference.

\begin{table}[H]
\centering
\caption{Coverage of the intervals after the experiment}\label{tab:coverage}
\begin{tabular}{llcccc}
\hline
Design & Target & Delta & Multiplier & Finite & Reversed \\
\hline
Two arms & Average effect & 0.949 & 0.946 & 1.000 & 0.000 \\
 & $w(u)=u$ & 0.947 & 0.948 & 1.000 & 0.000 \\
Five tied arms & Average effect & 0.946 & 0.944 & 1.000 & 0.000 \\
 & $w(u)=u$ & 0.943 & 0.938 & 1.000 & 0.000 \\
Seventeen arms, ends 0, 1 & Average effect & 0.866 & 0.856 & 1.000 & 0.000 \\
 & $w(u)=u$ & 0.828 & 0.902 & 1.000 & 0.875 \\
Seventeen arms, ends 0.02, 0.98 & Average effect & 0.875 & 0.876 & 1.000 & 0.000 \\
 & $w(u)=u$ & 0.847 & 0.913 & 1.000 & 0.754 \\
\hline
\end{tabular}
\begin{minipage}{0.95\textwidth}
\vspace{0.5em}
\footnotesize Notes. Share of 2{,}000 samples in which the interval contains the whole population identified set, with a Monte Carlo standard error of about 0.005 at the nominal coverage level. Linear response functions, independent observations and a nominal level of 0.95. The two-arm design has propensities 0.035 and 0.355, the tied design has propensities 0.1, 0.1, 0.5, 0.5 and 0.9 with 100 observations each, and the seventeen-arm designs follow the arm sizes and take-up of the bidding group in Ghana. The multiplier bootstrap uses 199 draws of exponential weights and the standard deviation of the recomputed bounds with a normal critical value. The finite column uses simultaneous Hoeffding bands for all arm means and an exact bound on the quadratic remainder, and not the interval for the two extreme arms of Figure~\ref{fig:expost}. The last column is the share of samples in which the estimated lower bound exceeds the upper bound.
\end{minipage}
\end{table}

Table~\ref{tab:influence} reports the relative influence $\Delta_{\mathrm{cl}}$ of a unit of inference, defined in Section~\ref{sec:inference}, for the designs of Table~\ref{tab:ghana}. In Ghana the median over the splits is between 0.43 and 0.71 and the largest value is 0.93, for $w(u)=u$ with a pilot of 40 percent over the three prices, while in Malawi the units are smaller relative to the sample and the median is between 0.11 and 0.42. The calibration has values between 0.14 and 0.84, but it is not a valid interval and only measures the cost of learning the propensities.

\begin{table}[H]
\centering
\caption{Relative influence of a unit of inference}\label{tab:influence}
\begin{tabular}{llccccc}
\hline
 & & No & \multicolumn{2}{c}{Pilot by arm} & \multicolumn{2}{c}{Pilot with bids} \\
Design & Target & pilot & 20\% & 40\% & 20\% & 40\% \\
\hline
Three prices & ATE & 0.56 & 0.59 (0.66) & 0.61 (0.70) & & \\
Three prices & $w(u)=u$ & 0.56 & 0.65 (0.72) & 0.71 (0.93) & & \\
Seventeen prices & ATE & 0.43 & 0.45 (0.51) & 0.48 (0.57) & 0.48 (0.52) & 0.51 (0.59) \\
Seventeen prices & $w(u)=u$ & 0.43 & 0.46 (0.49) & 0.50 (0.58) & 0.45 (0.51) & 0.50 (0.59) \\
Mwanza & ATE & 0.11 & 0.12 (0.12) & 0.14 (0.15) & & \\
Mwanza & $w(u)=u$ & 0.11 & 0.15 (0.17) & 0.20 (0.21) & & \\
Neno & ATE & 0.32 & 0.36 (0.37) & 0.42 (0.45) & & \\
Neno & $w(u)=u$ & 0.32 & 0.36 (0.37) & 0.42 (0.45) & & \\
\hline
\end{tabular}
\begin{minipage}{0.95\textwidth}
\vspace{0.5em}
\footnotesize Notes. $\Delta_{\mathrm{cl}}=\max_gR_g/\bar\sigma_{\mathrm{cl}}$ for the coefficients chosen in each cell of Table~\ref{tab:ghana}, with the main-sample units of inference. Pilot entries are medians over the 51 random splits, with the largest value in parentheses.
\end{minipage}
\end{table}

The condition $\Delta_{\mathrm{cl}}\to0$ is asymptotic, and a small value does not ensure the coverage of the interval of \citet{armstrong2018optimal} in a given sample. Consider 20 units of inference of equal size in a single arm with the band $[0,1]$, the coefficients $a=1$ and $b=-1$ of the design without a pilot and a worst-case bias of one half for the average treatment effect. If the propensity is zero, so that nobody is treated, the treated outcome is zero and the untreated outcome is one Bernoulli draw with mean $q$ shared by all members of a unit, the estimator takes 21 values and $\Delta_{\mathrm{cl}}=0.45$. The exact binomial probability gives coverage of 0.923 when $q=0.534$ and of 0.942 when $q=0.5$, and with 60 units and $q=0.5062$ the coverage is 0.936, while the finite-sample interval has coverage of at least 0.95 in the first case. The variance bound is attained when $q=0.5$ and nearly attained in the other two cases, so that the shortfall in coverage occurs with a valid variance bound and comes from the discreteness of the estimator. For the Ghana samples I therefore simulate the designs of Table~\ref{tab:ghana} on the observed compounds. Each process draws a latent type $U_i$, sets $D_i=\mathbf 1\{U_i\le p_k\}$ for a take-up curve $p$ in the band and $Y_i(d)=\mathbf 1\{V_{g,d}<m_d(U_i)\}$, where $V_{g,d}$ is common to the compound, and computes the target from the same process, so that the bias is the one that the process produces. The take-up curves are the ends of the band, the isotonic estimate on the whole sample when it lies in the band, the curve that maximizes the bias of the coefficients on the grid, the flat curve at one half when the band is $[0,1]$ and convex combinations of these curves. The response functions are $m_d=\lambda m_d^*+(1-\lambda)q_d$, where $m_d^*$ is the response that moves the bias to its largest value in one direction and is set to $q_d$ where it barely changes the bias, with $\lambda$ in $\{0,0.5,0.9,1\}$ and $q_d$ between 0.40 and 0.60. The latent type is shared within the compound, independent across households or shared in a random half of the compounds, and the outcome shocks of the two treatment states are equal, antithetic or independent. Without a pilot I use the four designs of the table, and with a pilot of 40 percent I use, for three designs, the split with the largest $\Delta_{\mathrm{cl}}$. I evaluate each of the 46{,}683 configurations with 2{,}000 samples, keep one configuration for each distinct pattern of coverage indicators and simulate the 20 configurations with the lowest coverage of each design again with 100{,}000 new samples, which gives a Monte Carlo standard error of about 0.0007.

In Table~\ref{tab:clustercov}, the lowest coverage among these configurations is between 0.950 and 0.952 without a pilot and between 0.960 and 0.972 with a pilot, where the main sample uses the nominal level of 0.96 given the band, and the split with $\Delta_{\mathrm{cl}}=0.93$ has coverage of 0.965. All the selected configurations have $\lambda=1$ and an absolute bias between 99.80 and 99.95 percent of the certified worst-case bias. The process of the example above with $q=0.5$, applied to the Ghana compounds without a pilot, has coverage of 0.952 in the three-price group and 0.950 in the bidding group. A possible explanation is that the compounds have different sizes, so that the estimator is much less discrete than in the example with units of equal size.

\begin{table}[H]
\centering
\caption{Coverage of the interval of Armstrong and Kolesár on the Ghana compounds}\label{tab:clustercov}
\begin{tabular}{lllcccc}
\hline
Design & Target & Pilot & $\Delta_{\mathrm{cl}}$ & $G_{\mathrm{eff}}$ & Nominal & Lowest coverage \\
\hline
Three prices & ATE & None & 0.56 & 58.8 & 0.95 & 0.9501 \\
Three prices & $w(u)=u$ & None & 0.56 & 58.8 & 0.95 & 0.9511 \\
Seventeen prices & ATE & None & 0.43 & 92.6 & 0.95 & 0.9496 \\
Seventeen prices & $w(u)=u$ & None & 0.43 & 92.6 & 0.95 & 0.9519 \\
Three prices & ATE & By arm, 40\% & 0.70 & 35.8 & 0.96 & 0.9599 \\
Three prices & $w(u)=u$ & By arm, 40\% & 0.93 & 22.9 & 0.96 & 0.9645 \\
Seventeen prices & $w(u)=u$ & Bids, 40\% & 0.59 & 52.1 & 0.96 & 0.9721 \\
\hline
\end{tabular}
\begin{minipage}{0.95\textwidth}
\vspace{0.5em}
\footnotesize Notes. Lowest coverage among the 20 configurations of each design simulated again with 100{,}000 samples, with a Monte Carlo standard error of about 0.0007. $G_{\mathrm{eff}}=(\sum_gq_g^2)^2/\sum_gq_g^4$ is the effective number of units of inference. With a pilot, the design is the split with the largest $\Delta_{\mathrm{cl}}$ among the 51 of Table~\ref{tab:ghana}, and the nominal level of the main sample is 0.96 given the band, with $\gamma=0.01$ for the band.
\end{minipage}
\end{table}

\end{document}